\documentclass[longauth]{aa}  
\usepackage{siunitx}

\usepackage{listings}
\usepackage{xcolor}

\lstdefinelanguage{SQLCustom}{
  language=SQL,
  basicstyle=\ttfamily\small,
  keywordstyle=\color{blue}\bfseries,
  stringstyle=\color{red},
  commentstyle=\color{gray}\itshape,
  breaklines=true,
  showstringspaces=false,
  frame=single,
  numbers=left,
  numberstyle=\tiny\color{gray}
}

\usepackage{graphicx}
\usepackage{txfonts}
\usepackage{multirow}

\def\comments{true}
\ifx\comments\undefined

\def\OM#1{}
\def\YF#1{}

\else
\fi

\makeatletter
\DeclareRobustCommand*{\fieldName}[1]{%
    \begingroup\@fieldName\scantokens{\texttt{\small
    {#1}}\noexpand}\endgroup}
\begingroup\lccode`\~=`\_\relax
\lowercase{\endgroup\def\@fieldName{\catcode`\_=\active \let~\_}}
\makeatother

\providecommand{\linktodoct}{https://gea.esac.esa.int/archive/documentation/GDR4}
\providecommand{\linktoap}[2]{\href{\linktodoct/Gaia_archive/chap_datamodel/sec_dm_astrophysical_parameters/ssec_dm_#1.html\##1-#2}{\fieldName{#2}\xspace}}
\providecommand{\linktoaptab}[1]{\href{\linktodoct/Gaia_archive/chap_datamodel/sec_dm_astrophysical_parameters/ssec_dm_#1.html\##1}{\fieldName{#1}\xspace}}
\providecommand{\linktorv}[2]{\href{\linktodoct/Gaia_archive/chap_datamodel/sec_dm_spectroscopy/ssec_dm_#1.html\##1-#2}{\fieldName{#2}\xspace}}
\providecommand{\linktorvtab}[1]{\href{\linktodoct/Gaia_archive/chap_datamodel/sec_dm_spectroscopy/ssec_dm_#1.html\##1}{\fieldName{#1}\xspace}}

\providecommand{\linktoallsource}[2]{\href{\linktodoct/Gaia_archive/chap_datamodel/sec_dm_all--source_catalogues/ssec_dm_#1.html\##1-#2}{\fieldName{#2}\xspace}}
\providecommand{\linktoallsourcetab}[1]{\href{\linktodoct/Gaia_archive/chap_datamodel/sec_dm_all--source_catalogues/ssec_dm_#1.html\##1}{\fieldName{#1}\xspace}}

\providecommand{\linktomainsource}[2]{\href{\linktodoct/Gaia_archive/chap_datamodel/sec_dm_main_source_catalogue/ssec_dm_#1.html\##1-#2}{\fieldName{#2}\xspace}}

\providecommand{\linksubsecap}[2]{\href{\linktodoct/Data_analysis/chap_cu8par/sec_cu8par_apsis/ssec_cu8par_apsis_espels.html\##1}{#2\xspace}}

\newcommand{\teff}[0]{\ensuremath{T_{\mathrm{eff}}}}
\newcommand{\logg}[0]{\ensuremath{\log g}}

\newcommand{\halpha}[0]{\ensuremath{\mathrm{H}\alpha}}
\newcommand{\ralpha}[0]{\ensuremath{R_\mathrm{\alpha}}}
\newcommand{\pew}[0]{\ensuremath{\mathrm{pEW(H}\alpha\mathrm{)}}}

\newcommand{\Gaia}[0]{\textit{Gaia}}

\newcommand{\GDRfour}[0]{\Gaia\ DR4}
\newcommand{\GDRfive}[0]{\Gaia\ DR5}

\providecommand{\orcit}[1]{\protect\href{https://orcid.org/#1}{\protect\includegraphics[width=8pt]{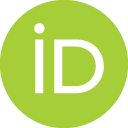}}}

\usepackage{hyperref}
\hypersetup{
    colorlinks = true,
    linkcolor = blue,
    citecolor = blue,
    filecolor = blue,
    urlcolor = blue
}

\urldef{\espissue}\url{https://www.cosmos.esa.int/web/gaia/dr4-known-issues#APMissingESPELS}
\usepackage[normalem]{ulem}

\begin{document} 

\newpage 

   \title{\Gaia\ Data Release 4: Processing of emission-line stars\\by the RVS and Apsis pipelines}

   \titlerunning{Processing of emission-line stars by the RVS and Apsis pipelines in \GDRfour}
        \authorrunning{Y.~Fr\'emat et al.}

\author{
Y.~Fr\'emat\inst{\ref{inst:rob}}\thanks{\url{yves.fremat@observatory.be}}
\and O.~Marchal\inst{\ref{inst:cds}}
\and R.~Blomme\inst{\ref{inst:rob}}
\and O.~L.~Creevey\inst{\ref{inst:lagrange}} 
\and P.~Sartoretti\inst{\ref{inst:unidia},\ref{inst:lyra}}  
\and C.~A.~L.~Bailer-Jones\inst{\ref{inst:mpia}} 
\and R.~Drimmel\inst{\ref{inst:inaf-torino}} 
\and A.~Guerrier\inst{\ref{inst:cnes}}
\and D.~Katz\inst{\ref{inst:lyra}}
\and P.~Panuzzo\inst{\ref{inst:unidia},\ref{inst:lyra}}
\and G.~M.~Seabroke\inst{\ref{inst:mssl}}
\and C.~Soubiran\inst{\ref{inst:lab-bordeaux}} 
\and F.~Th\'{e}venin\inst{\ref{inst:lagrange}} 
\and R.~Andrae\inst{\ref{inst:mpia},\ref{inst:dza}}
\and K.~Benson\inst{\ref{inst:mssl}}
\and L.~Delchambre\inst{\ref{inst:liege}}
\and M.~Fouesneau\inst{\ref{inst:mpia}} 
\and D.~Garabato\inst{\ref{inst:udc},\ref{inst:citic-udc}}
\and P.~Garc\'{i}a-Lario\inst{\ref{inst:esa-esac}} 
\and D.~Hatzidimitriou\inst{\ref{inst:athens-univ}} 
\and U.~Heiter\inst{\ref{inst:uppsala-obs}} 
\and R.~Haigron\inst{\ref{inst:unidia},\ref{inst:lyra}}
\and S.~Jamal\inst{\ref{inst:mpia}} 
\and A.~C.~Lanzafame\inst{\ref{inst:inaf-catania},\ref{inst:univ-catania}} 
\and A.~Lobel\inst{\ref{inst:rob}} 
\and A.~Lorca\inst{\ref{inst:aurora-esac}} 
\and I.~Oreshina-Slezak\inst{\ref{inst:lagrange}} 
\and F.~Pailler\inst{\ref{inst:cnes}} 
\and M.~Smith\inst{\ref{inst:mssl}}
\and A.~Recio-Blanco\inst{\ref{inst:lagrange}} 
\and L.~M.~Sarro\inst{\ref{inst:uned}} 
\and R.~Sordo\inst{\ref{inst:inaf-padova}} 
\and E.~Utrilla\inst{\ref{inst:aurora-esac}} 
\and A.~Vallenari\inst{\ref{inst:inaf-padova}} 
\and H.~Zhao\inst{\ref{inst:inner-mongolia}} 
\and A.~Abreu Aramburu\inst{\ref{inst:ucm}} 
\and M.~A.~\'{A}lvarez\inst{\ref{inst:udc},\ref{inst:citic-udc}} 
\and S.~Baig\inst{\ref{inst:hertfordshire}} 
\and S.~Baker\inst{\ref{inst:mssl}}
\and A.~Barbier\inst{\ref{inst:cnes}} 
\and N.~Baudeau\inst{\ref{inst:telespazio-cnes}} 
\and I.~Bellas-Velidis\inst{\ref{inst:noa}} 
\and J.~Bland-Hawthorn\inst{\ref{inst:sydney}} 
\and N.~Brouillet\inst{\ref{inst:lab-bordeaux}} 
\and R.~Carballo\inst{\ref{inst:cantabria}} 
\and L.~Casamiquela\inst{\ref{inst:lyra}}
\and A.~Chiavassa\inst{\ref{inst:lagrange}} 
\and D.~Chosson\inst{\ref{inst:unidia},\ref{inst:lyra}}  
\and W.~J.~Cooper\inst{\ref{inst:hertfordshire},\ref{inst:inaf-torino}} 
\and A.~Couanon\inst{\ref{inst:thales-cnes}} 
\and N.~Cristi-Cambiaso\inst{\ref{inst:lagrange},\ref{inst:cerga-acri}} 
\and M.~Cropper\inst{\ref{inst:mssl}} 
\and C.~Dafonte\inst{\ref{inst:udc},\ref{inst:citic-udc}} 
\and Y.~Damerdji\inst{\ref{inst:craag},\ref{inst:liege},\ref{inst:crma}} 
\and P.~de Laverny\inst{\ref{inst:lagrange}} 
\and T.~E.~Dharmawardena\inst{\ref{inst:mpia},\ref{inst:flatiron},\ref{inst:monash}} 
\and F.~Di Giacomo\inst{\ref{inst:inaf-padova}} 
\and C.~Dolding\inst{\ref{inst:mssl}}
\and C.~Fouron\inst{\ref{inst:telespazio-cnes}} 
\and A.~Gomez\inst{\ref{inst:udc}} 
\and E.~Gosset\inst{\ref{inst:liege}} 
\and B.~Grieger\inst{\ref{inst:aurora-esac}}
\and A.~Helmer\inst{\ref{inst:thales-cnes}} 
\and C.~Hottier\inst{\ref{inst:unidia}}  
\and P. Huijse\inst{\ref{inst:kuleuven}}
\and G.~Kordopatis\inst{\ref{inst:lagrange}}
\and A.~J.~Korn\inst{\ref{inst:uppsala-obs}}
\and Y.~Lasne\inst{\ref{inst:thales-cnes}}
\and Y.~Lebreton\inst{\ref{inst:rennes-ipr},\ref{inst:lyra}}
\and E.~Licata\inst{\ref{inst:inaf-torino}}
\and M.~Manteiga\inst{\ref{inst:udc},\ref{inst:citic-udc}}
\and C.~P.~Marcellino\inst{\ref{inst:inaf-catania}}
\and D.~J.~Marshall\inst{\ref{inst:irap}}
\and D.~Mascarenhas\inst{\ref{inst:thales-cnes}}
\and T.~Mazeh\inst{\ref{inst:israel}} 
\and Sz.~M\'{e}sz\'{a}ros\inst{\ref{inst:konkoly},\ref{inst:elte-gothard}} 
\and D.~Mohamed\inst{\ref{inst:sii-cnes}} 
\and N.~Nardetto\inst{\ref{inst:lagrange}} 
\and C.~Navarrete\inst{\ref{inst:lagrange},\ref{inst:utfsm}}
\and C.~Ordenovic\inst{\ref{inst:lagrange}} 
\and P.~A.~Palicio\inst{\ref{inst:lagrange},\ref{inst:iac},\ref{inst:ull}}
\and L.~Pallas-Quintela\inst{\ref{inst:udc},\ref{inst:citic-udc}} 
\and X.~P\'{e}rez-Couto\inst{\ref{inst:udc},\ref{inst:citic-udc}} 
\and E.~Poggio\inst{\ref{inst:inaf-torino}} 
\and A.~Polidoro\inst{\ref{inst:thales-cnes}} 
\and F.~Riclet\inst{\ref{inst:cnes}} 
\and C.~Robin\inst{\ref{inst:thales-cnes}}
\and F.~Royer\inst{\ref{inst:lyra}}
\and D.~Ruz-Mieres\inst{\ref{inst:cambridge}}
\and R.~Santove\~{n}a\inst{\ref{inst:udc},\ref{inst:citic-udc}} 
\and M.~Schultheis\inst{\ref{inst:lagrange}}
\and A.~Silvelo\inst{\ref{inst:citic-udc}} 
\and R.~L.~Smart\inst{\ref{inst:inaf-torino},\ref{inst:hertfordshire}} 
\and O.~Snaith\inst{\ref{inst:news},\ref{inst:unidia}}
\and E.~Spitoni\inst{\ref{inst:inaf-trieste}} 
\and T.~Tepper-Garc\'{\i}a\inst{\ref{inst:sydney}} 
\and G.~Torralba Elipe\inst{\ref{inst:udc},\ref{inst:unir},\ref{inst:citic-udc}} 
\and E.~Trentin\inst{\ref{inst:inaf-capodimonte}} 
\and A.~Ulla\inst{\ref{inst:vigo-physics},\ref{inst:vigo-cim}} 
\and O.~Vanel\inst{\ref{inst:unidia},\ref{inst:lyra}}
\and K.~Weingrill\inst{\ref{inst:aip}}
\and J.~Zorec\inst{\ref{inst:iap}}
\and D.~Bashi\inst{\ref{inst:israel}} 
\and E.~Caffau\inst{\ref{inst:lyra}}
\and L.~Chemin\inst{\ref{inst:cds}}
\and M.~Dirk\inst{\ref{inst:hertfordshire},\ref{inst:inaf-torino}} 
\and S.~Faigler\inst{\ref{inst:israel}} 
\and N.~Leclerc\inst{\ref{inst:unidia},\ref{inst:lyra}}
\and J.~Portell\inst{\ref{inst:barcelona}} 
\and H.~E.~Huckle\inst{\ref{inst:mssl}}
}

\institute{
      \label{inst:rob}Royal Observatory of Belgium, 3 avenue circulaire, 1180 Brussels, Belgium
      \and \label{inst:cds}Observatoire Astronomique de Strasbourg, Universit\'{e} de Strasbourg, CNRS, UMR 7550, 11 rue de l'Universit\'{e}, 67000 Strasbourg, France
      \and \label{inst:lagrange}Universit\'{e} C\^{o}te d'Azur, Observatoire de la C\^{o}te d'Azur, CNRS, Laboratoire Lagrange, Bd de l'Observatoire, CS 34229, 06304 Nice Cedex 4, France
      \and \label{inst:unidia}UNIDIA, Observatoire de Paris, Universit\'e PSL, CNRS, 5 place Jules Janssen, 92190 Meudon, France
      \and \label{inst:lyra}LIRA, Observatoire de Paris, Universit\'{e} PSL, Sorbonne Universit\'{e}, Universit\'{e} Paris Cit\'{e}, CY Cergy Paris Universit\'{e}, CNRS, 5 Place Jules Janssen, 92190 Meudon, France
      \and \label{inst:mpia}Max Planck Institute for Astronomy, K\"{o}nigstuhl 17, 69117 Heidelberg, Germany
      \and \label{inst:inaf-torino}INAF - Osservatorio Astrofisico di Torino, via Osservatorio 20, 10025 Pino Torinese (TO), Italy
      \and \label{inst:cnes}CNES Centre Spatial de Toulouse, 18 avenue Edouard Belin, 31401 Toulouse Cedex 9, France
      \and \label{inst:mssl}Mullard Space Science Laboratory, University College London, Holmbury St Mary, Dorking, Surrey RH5 6NT, United Kingdom
      \and \label{inst:lab-bordeaux}Laboratoire d'astrophysique de Bordeaux, Univ. Bordeaux, CNRS, B18N, all{\'e}e Geoffroy Saint-Hilaire, 33615 Pessac, France
      \and \label{inst:dza}Deutsches Zentrum f\"{u}r Astrophysik, Postplatz 1, 02826 G\"{o}rlitz, Germany
      \and \label{inst:liege}Institut d'Astrophysique et de G\'{e}ophysique, Universit\'{e} de Li\`{e}ge, 19c, All\'{e}e du 6 Ao\^{u}t, B-4000 Li\`{e}ge, Belgium
      \and \label{inst:udc}Universidade da Coru\~{n}a (UDC), Department of Computer Science and Information Technologies, Campus de Elvi\~{n}a s/n, 15071, A Coru\~{n}a, Galicia, Spain
      \and \label{inst:citic-udc}CIGUS CITIC, Centre for Information and Communications Technologies Research, Universidade da Coru\~{n}a, Campus de Elvi\~{n}a s/n, 15071 A Coru\~{n}a, Galicia, Spain
      \and \label{inst:esa-esac}European Space Agency (ESA), European Space Astronomy Centre (ESAC), Camino bajo del Castillo, s/n, 28692 Villanueva de la Ca\~{n}ada, 28692 Madrid, Spain
      \and \label{inst:athens-univ}Department of Physics, Section of Astrophysics, Astronomy and Mechanics, National and Kapodistrian University of Athens, University Campus Zografos, GR 15784, Athens, Greece
      \and \label{inst:uppsala-obs}Observational Astrophysics, Division of Astronomy and Space Physics, Department of Physics and Astronomy, Uppsala University, Box 524, 751 20 Uppsala, Sweden
      \and \label{inst:inaf-catania}INAF - Osservatorio Astrofisico di Catania, via S. Sofia 78, 95123 Catania, Italy
      \and \label{inst:univ-catania}Dipartimento di Fisica e Astronomia "Ettore Majorana", Universit\`{a} di Catania, Via S. Sofia 64, 95123 Catania, Italy
      \and \label{inst:aurora-esac}Aurora Technology for European Space Agency (ESA), European Space Astronomy Centre (ESAC), Camino bajo del Castillo, s/n, 28692 Villanueva de la Ca\~{n}ada, 28692 Madrid, Spain
      \and \label{inst:uned}Dpto. de Inteligencia Artificial, UNED, c/ Juan del Rosal 16, 28040 Madrid, Spain
      \and \label{inst:inaf-padova}INAF - Osservatorio astronomico di Padova, Vicolo Osservatorio 5, 35122 Padova, Italy
      \and \label{inst:inner-mongolia}Institute of Astronomy and Physics, Inner Mongolia University, Hohhot 010021, People's Republic of China
      \and \label{inst:ucm}Universidad Complutense de Madrid, Av. Complutense, s/n, Moncloa - Aravaca, 28040 Madrid, Spain
      \and \label{inst:hertfordshire}Centre for Astrophysics Research, University of Hertfordshire, College Lane, AL10 9AB, Hatfield, United Kingdom
      \and \label{inst:telespazio-cnes}Telespazio for CNES Centre Spatial de Toulouse, 18 avenue Edouard Belin, 31401 Toulouse Cedex 9, France
      \and \label{inst:noa}National Observatory of Athens, I. Metaxa and Vas. Pavlou, Palaia Penteli, 15236 Athens, Greece
      \and \label{inst:sydney}Sydney Institute for Astronomy, School of Physics, University of Sydney, NSW 2006, Australia
      \and \label{inst:sii-cnes}SII for CNES Centre Spatial de Toulouse, 18 avenue Edouard Belin, 31401 Toulouse Cedex 9, France
      \and \label{inst:cantabria}Dpto. de Matem\'{a}tica Aplicada y Ciencias de la Computaci\'{o}n, Univ. de Cantabria, ETS Ingenieros de Caminos, Canales y Puertos, Avda. de los Castros s/n, 39005 Santander, Spain
      \and \label{inst:thales-cnes}Thales Services for CNES Centre Spatial de Toulouse, 18 avenue Edouard Belin, 31401 Toulouse Cedex 9, France
      \and \label{inst:cerga-acri}Centre d’Etudes et de Recherche de Grasse (CERGA), ACRI-ST, Avenue Nicolas Copernic, Grasse, 06130, Provence-Alpes-C\^{o}te-d’Azur, France
      \and \label{inst:craag}CRAAG - Centre de Recherche en Astronomie, Astrophysique et G\'{e}ophysique, Route de l'Observatoire Bp 63 Bouzareah 16340, Alger
      \and \label{inst:crma}Research Center in Applied Mathematics, CRMA. Sidi Abdellah Scientific and Technological Hub, Algeria
      \and \label{inst:flatiron}Center for Computational Astrophysics, Flatiron Institute, 162 Fifth Ave, New York, NY 10010, USA
      \and \label{inst:monash}Monash University, 10 College Walk, Monash University, Clayton, VIC 3800, Australia
      \and \label{inst:rennes-ipr}Universit\'{e} Rennes, CNRS, IPR (Institut de Physique de Rennes) - UMR 6251, 35000 Rennes, France
      \and \label{inst:irap}Institut de Recherche en Astrophysique et Plan\'{e}tologie (IRAP), CNRS, CNES, Universit\'{e} de Toulouse, France
      \and \label{inst:israel}School of Physics and Astronomy, Tel Aviv University, Tel Aviv 6997801, Israel
      \and \label{inst:konkoly}Konkoly Observatory, HUN-REN Research Centre for Astronomy and Earth Sciences, MTA Centre of Excellence, H-1121, Konkoly Thege Mikl\'os \'ut 15-17, Budapest, Hungary
      \and \label{inst:elte-gothard}ELTE E\"{o}tv\"{o}s Lor\'and University, Gothard Astrophysical Observatory, 9700, Szombathely, Szent Imre H. st. 112, Hungary
      \and \label{inst:utfsm}Departamento de F\'{i}sica, Universidad T\'{e}cnica Federico Santa Mar\'{i}a, Vicu\~{n}a Mackenna 3939, San Joaqu\'{i}n, Santiago de Chile, Chile
      \and \label{inst:iac}IAC - Instituto de Astrofisica de Canarias, Via L\'{a}ctea s/n, 38200 La Laguna S.C., Tenerife, Spain
      \and \label{inst:ull}Department of Astrophysics, University of La Laguna, Via L\'{a}ctea s/n, 38200 La Laguna S.C., Tenerife, Spain
      \and \label{inst:news}School of Mathematics, Statistics and Physics, Newcastle University, Newcastle upon Tyne, NE1 7RU, UK
      \and \label{inst:inaf-trieste}INAF - Osservatorio Astronomico di Trieste, via G.B. Tiepolo 11, 34143, Trieste, Italy
      \and \label{inst:unir}Escuela Superior de Ingenier\'{i}a y Tecnolog\'{i}a - Universidad Internacional de la Rioja, Spain
      \and \label{inst:inaf-capodimonte}INAF - Osservatorio Astronomico di Capodimonte, Via Moiariello 16, 80131, Napoli, Italy
      \and \label{inst:vigo-physics}Applied Physics Department, Universidade de Vigo, 36310 Vigo, Spain
      \and \label{inst:vigo-cim}Centro de Investigaci\~{o}n Mari\~{n}a, Universidade de Vigo, CIM/GEOMA, 36310 Vigo, Galicia, Spain
      \and \label{inst:aip}Leibniz Institute for Astrophysics Potsdam (AIP), An der Sternwarte 16, 14482 Potsdam, Germany
      \and \label{inst:iap}Sorbonne Universit\'{e}, CNRS, UMR7095, Institut d'Astrophysique de Paris, 98bis bd. Arago, 75014 Paris, France
      \and \label{inst:barcelona}Institut de Ci\`{e}ncies del Cosmos, Universitat de Barcelona (IEEC-UB), Mart\'{i} i Franqu\`{e}s 1, 08028 Barcelona, Spain
      \and \label{inst:cambridge}Institute of Astronomy, University of Cambridge, Madingley Road, Cambridge CB3 0HA, UK
      \and \label{inst:kuleuven}Institute of Astronomy, Celestijnenlaan 200D bus 2401, 3001 Leuven, Belgium
}
   \date{Accepted 16 November 2026}

  \abstract
   {Various types of stars show emission lines in their spectrum, providing valuable information on their circumstellar environment and stellar activity. These spectroscopic features often vary with time, providing valuable insight into the dynamics of the phenomena involved. For the first time, the fourth release of the \Gaia\ catalogue contains epoch RVS and BP/RP spectra acquired over 66 months of observations. It offers the opportunity to study these stars as well as their spectroscopic variability.
    }
   {This paper presents the results obtained by the RVS pipeline and by the Apsis ESP-ELS module. It provides an overview of the information related to emission lines available in the catalogue derived from the RVS and BP/RP spectra, respectively.}
   {We compared the results obtained via the two approaches in order to assess their strengths and weaknesses. They are also compared to existing databases and surveys, and their statistical properties are analysed. 
   }
   {
The RVS and Apsis approaches identify complementary samples of emission-line sources. They provide information on the presence of emission in the RVS and BP/RP spectra, on the strength of the H$\alpha$ line, and, in some cases, on the stellar class to which the object may belong.
We find \num{2132} sources identified by both approaches, while \num{10033} were only detected from the RVS spectra and \num{34549}  were only detected by Apsis. The differences between 
the samples are related to the different wavelength domains, resolving power, and magnitude ranges. 
The ESP-ELS sample is dominated by OBA emission-line stars, while the RVS sample contains 
a higher number of cooler and evolved objects. Comparisons with other catalogues also show the existing contamination 
by carbon stars in the RVS results and by long-period variables showing emission among the ESP-ELS candidate Herbig stars. 
A small number of red and possibly new Wolf--Rayet star candidates are also identified.
}
   {}

   \keywords{Stars: variables: T Tauri, Herbig Ae/Be -- Stars: Wolf-Rayet -- Stars: emission-line, Be -- Catalogues -- Techniques: spectroscopic
               }

   \maketitle
   \nolinenumbers

\section{Introduction}

The ESA \Gaia\ space mission \citep{DR1-DPACP-18} launched in December 2013 and ceased scientific observations on January 15 2025 after having collected astrometric data over 10.5 years for more than 2 billion stars.{
It also obtained low-resolution spectra covering the entire optical range from the Blue and Red Photometers (i.e. BP/RP data), making it possible to determine the chromatic correction needed to improve astrometry. The BP/RP instruments provide low-resolution dispersed spectrophotometry for two partially overlapping intervals: BP (330--680 nm) and RP (640--1050 nm). In both passbands, the effective spectral resolution of the internally calibrated sampled spectra decreases with wavelength from $\sim$70 to 20 in the BP and from 50 to 30 in the RP \citep{EDR3-DPACP-120, DR4-DPACP-287}. Therefore, despite the strong sensitivity drop at its blue edge, the RP passband delivers the most precise measurement of the H$\alpha$ line, making it very useful for the identification of emission-line stars. 
}

{
In addition, the \Gaia\ satellite acquired higher resolution spectra with the Radial Velocity Spectrometer (RVS), which was aiming at transforming \Gaia's 3D Galactic map into a dynamic survey of the Milky Way. The data from the RVS is centred on the lines of the \ion{Ca}{ii} triplet (CaT) in the near-infrared and on the higher members (i.e. involving higher $n$) of the Paschen series. It covers the wavelength range from 846 to 870~nm with a median resolving power of $\sim$\num{11500} \citep{DR2-DPACP-46}. Processed by the RVS pipeline \citep{DR4-DPACP-241}, the data yield calibrated spectra that allow the measurement of radial velocities \citep{DR4-DPACP-240,DR4-DPACP-247,DR4-DPACP-249,DR4-DPACP-270, DR4-DPACP-243} and line-broadening velocities \citep{DR4-DPACP-242}. In some cases, the RVS spectra reveal emission features in the CaT and Paschen lines, providing complementary information for flagging emission-line stars.
}

With its fourth data release (\GDRfour), the \Gaia\  Data Processing and Analysis Consortium (DPAC) is publishing an unprecedented amount of combined, time-averaged, mean BP/RP spectra \citep{DR4-DPACP-282} and mean RVS spectra \citep{DR4-DPACP-241}, as well as the corresponding epoch spectra covering the first half of the mission. {As data processing takes several years, \GDRfour\ indeed covers only the first 66 months of observations acquired by the satellite, corresponding to the nominal five-year mission and an additional six months \citep{2023A&A...674A...1G}. Despite this, it already provides a representative preview of the final Gaia catalogue (\GDRfive), while offering considerable potential for new scientific discoveries.}

In most cases, the spectra are expected to show absorption spectroscopic features. However, emission-line stars (ELSs) represent a small but interesting and significant subset of objects that are known to exhibit line emission in their spectra, and particularly in the optical domain. The origin of the emission depends on the object type and is usually related to chromospheric activity, stellar winds, circumstellar envelopes, matter accretion, mass transfer in binaries, and so on.

In the CDS\footnote{Centre de données astronomiques de Strasbourg: \url{https://simbad.u-strasbg.fr/simbad/}} SIMBAD 
database \citep{2000AAS..143....9W} about 1.4\% of stars are identified as ELSs. Although selection biases are expected, it suggests that a large number of ELSs could be found in the \Gaia\ catalogue.
In practice, the effectiveness of detecting emission features depends heavily on the emission intensity, the wavelength range, the resolving power, the signal-to-noise ratio of the data, and the methods employed. Despite these limitations, identifying the most intense emission lines remains useful, as the \Gaia\ DPAC algorithms base their measurements on synthetic spectra calculated for hydrostatic atmospheres not exhibiting chromospheric activity, stellar winds, or circumstellar envelopes. They further ignore the pre-main-sequence (PMS) nature of certain stellar classes. Therefore, in addition to the statistical information it provides, ELS tagging can be used to explore or quantify the impact of the assumptions made to determine the radial velocity or astrophysical parameters (APs). 

This paper complements the online documentation \citep[\href{\linktodoct/Data_processing/chap_cu6spe/}{Chap.\,6} and \href{\linktodoct/Data_analysis/chap_cu8par/}{Chap.\,16} in][]{GaiaDR4Documentation} for the \Gaia\ DR4 archive by describing the information available for identifying emission-line stars in the \Gaia\ catalogue.
{This information was extracted from the epoch RVS and BP/RP time averaged spectra
by the RVS (Sect.~\ref{sec:methods.rvs}) and Apsis (ESP-ELS, Sect.~\ref{sec:methods.apsis}) pipelines \citep{DR4-DPACP-237, DR4-DPACP-245}, respectively.}
Table~\ref{tab:products} lists the corresponding fields directly related to the emission-line spectra that we discuss in the paper. For each field, it provides the name of the archive table in which the information is saved, as well as the pipeline that produced it, the units, the number of entries, and  additional remarks where needed in parentheses. When a different variable name is used in the paper {(e.g. \linktoap{ap_xp}{ew_espels_halpha}, \pew)}, it is noted after the field name. As is the case throughout the paper, the table and field names are hyperlinked to their corresponding online description. We present the statistics and distributions of the results in Sect.~\ref{sec:results}. In Sect.~\ref{sec:discussion}, we discuss the relative behaviour, properties, and robustness of the results provided by the two pipelines. The summary is given in Sect.~\ref{sec:conclusions}.

\begin{table*}[htbp]
    \centering  
    \caption{\textit{Gaia} DR4 products related to emission-line stars.\label{tab:products}}
    \begin{tabular}{lcrp{6cm}}
    \hline\hline
    field & units & nb. entries & remarks\\
\hline
\multicolumn{4}{c}{Table: \linktoaptab{ap_emission} (Apsis, CU8)}\\
\hline
\linktoap{ap_emission}{classlabel_espels} & - &  \num{33646}\\
\linktoap{ap_emission}{flags_espels_classlabel} & - &  \num{33646}\\
\linktoap{ap_emission}{classlabel_espels_mode} & - &  \num{33646}\\
\linktoap{ap_emission}{classprob_espels_wcstar} & - &  \num{33646}\\
\linktoap{ap_emission}{classprob_espels_wnstar} & - &  \num{33646}\\
\linktoap{ap_emission}{classprob_espels_pne} & - &  \num{33646}\\
\linktoap{ap_emission}{classprob_espels_bestar} & - &  \num{33213}\\
\linktoap{ap_emission}{classprob_espels_ttauristar} & - &  \num{33213}\\
\linktoap{ap_emission}{classprob_espels_herbigstar} & - &  \num{33213}\\
\linktoap{ap_emission}{classprob_espels_dmestar} & - &  \num{33213}\\
\hline
\multicolumn{4}{c}{Table: \linktoaptab{ap_xp} (Apsis, CU8)}\\
\hline
\linktoap{ap_xp}{ew_espels_halpha}, \pew & nm &  \num{343809416}
\\
\linktoap{ap_xp}{ew_espels_halpha_uncertainty} & nm &  \num{343809416}\\
\linktoap{ap_xp}{ew_espels_halpha_flag} & - &  \num{343809416} & always '$0$'\\
\linktoap{ap_xp}{ew_espels_halpha_model}, \pew$^\mathrm{model}$ & nm &   \num{343809416}\\
\linktoap{ap_xp}{ew_espels_halpha_probability}, P(\halpha) & - &  \num{343965514}\\
\hline
\multicolumn{4}{c}{Table: \linktoallsourcetab{all_source_rvs} (RVS, CU6)}\\
\hline
\linktoallsource{all_source_rvs}{fraction_emission_lines} & -  & \num{12765} & The default value is set to zero. The number of entries is for non-zero values.\\
\hline
\multicolumn{4}{c}{DataLink: \linktorvtab{rvs_epoch_parameters_single} (RVS, CU6)}\\
\hline
\linktorv{rvs_epoch_parameters_single}{emission_lines} & - & \num{95167} & Is a boolean, which per default is set to \fieldName{false}. We only counted the values set to \fieldName{true}. \\
\linktorv{rvs_epoch_parameters_single}{els_probability} & - & \num{546491424} & Is a float[3], [0 ~ 1] (1 = emission). The value represents the number of transits (or epochs) with at least one transit having at least one CCD with a finite CCD \linktorv{rvs_epoch_parameters_single}{els_probability} value.\\

\hline
    \end{tabular}
\end{table*}

\section{Detection of emission in the RVS\label{sec:methods.rvs}}
To invalidate radial velocities from spectra affected by strong emission, the RVS pipeline flags emission features using a convolutional neural network (CNN) applied to the epoch (or transit) spectra. {Both terms (transit and epoch spectra) refer to individual spectra obtained during a single transit}. Therefore, because the detection is performed at the transit level, a given source can have some spectra flagged as showing emission lines and others not.

We chose to rely on a three-layer network complemented by a fully connected hidden layer and a final layer with a sigmoid activation function that provides a probability. We also randomly deactivated one fifth of the neurons (i.e. dropout regularisation) to reduce the risk of overfitting by preventing the network from relying too strongly on particular features. 

The effectiveness and precision of deep-learning classification methods such as CNNs rely, by construction, on the availability of a training sample that adequately represents the full dataset to be classified. Therefore, we gathered a list of known emission-line stars and systematically inspected the wavelength domain between 846 and 870 nm. To represent the population of stars exhibiting no significant emission in the RVS, the same was done to a random sample of targets that spanned the complete range of spectral types and magnitudes. We ended up with a training sample of 564 ELSs and \num{18359} without emission lines.

The CNN was trained on observed \Gaia\ RVS spectra that have the same wavelength coverage and number of bins. To improve performance in terms of convergence speed and numerical stability, we standardised the data to place them on a comparable scale. The methodology adopted consisted of first subtracting the mean of the spectra to obtain a zero-centred flux distribution and then dividing by its standard deviation. 

\subsection{RVS emission probability}

The RVS emission probability is given by the sigmoid function in single-transit (or epoch) data. The CNN was applied to the valid transit CCD strip spectra of all stars having $\linktoallsource{all_source_rvs}{external_apparent_grvs}\,\le\,13$ (about 1.532 billion CCD strip spectra), where the magnitude was derived from non-RVS (external) data usually by using {the relations given in \citet[][Eqs. 9 and 10]{DR3-DPACP-155}. These relations were used to transform the $G$ and $G_\mathrm{RP}$ magnitudes to $G_\mathrm{RVS}$.} The upper magnitude limit was chosen to limit the number of spurious detections (See Sect.~\ref{sec:rvs.pipeline}{)}.
The probability is therefore stored as a three position float array (i.e. one per CCD strip spectrum) in the field \linktorv{rvs_epoch_parameters_single}{els_probability} of the data product \linktorvtab{rvs_epoch_parameters_single}.

\begin{figure}[htbp]
\centering
\includegraphics[width=0.45\textwidth]{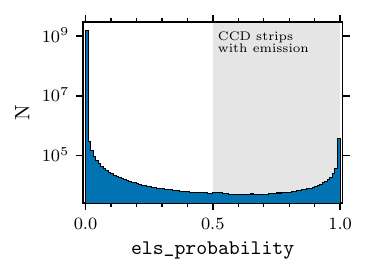}
\caption{Probability distribution of CCD strip spectra exhibiting emission features ($\linktoallsource{all_source_rvs}{external_apparent_grvs}\le13$). $N$ is the number of counts per 0.01 probability bins. Values of 0.5 or greater (shaded region) are assumed to have emission features strong enough to invalidate the RVS results.
A total of \num{753665} strips fall in this range of values.
}\label{fig:strip.probability}
\end{figure}

Figure~\ref{fig:strip.probability} shows that the probability distribution is bimodal, with strong peaks at zero and one, and fewer spectra distributed over a relatively flat part between the peaks. We empirically adopted a threshold of 0.5 to decide whether emission is present in a CCD strip. Three CCDs are usually available per transit or epoch. As the three CCD spectra are obtained within $\sim$13 s, they correspond to the same physical phase of the star (with or without emission). Consequently, the processing pipeline uses this repeated information to avoid spurious detections due to cosmics or any other random artefact. As a general rule {applied by the RVS pipeline to the CNN results}, an emission must be detected in at least two of the three valid CCD spectra to be taken into account. In this case, the field \linktorv{rvs_epoch_parameters_single}{emission_lines} of the corresponding transit is set to {\tt true}, and the corresponding \linktorv{rvs_epoch_parameters_single}{rv_validity_flag} is set directly to {\tt false}. 
If only one spectrum is valid or available for a given transit, no probability is derived and \linktorv{rvs_epoch_parameters_single}{emission_lines} remains set to {\tt false}. 

\subsection{Fraction of transits with emission lines\label{sec:frac}}

At the multiple transit level, the fraction of transit spectra with \linktorv{rvs_epoch_parameters_single}{emission_lines}~=~{\tt true} is stored in the field 
\linktoallsource{all_source_rvs}{fraction_emission_lines} of the \linktoallsourcetab{all_source_rvs} table. 
Because the detection of emission by the pipeline implies the invalidation of the corresponding RVS information, we favoured purity over completeness when flagging emission-line candidates. Therefore, it is only when this fraction exceeds 0.4 that all transit radial velocities and the source radial velocity --- as well as the non-ELS transits of this source --- are set to invalid with their corresponding values set to null. Contrary to the other mean spectra which are published in the rest frame of the star, the mean spectra of these ELSs are published in the solar barycentric reference frame.

\begin{figure}[htbp]
\centering
\includegraphics[width=0.4\textwidth]{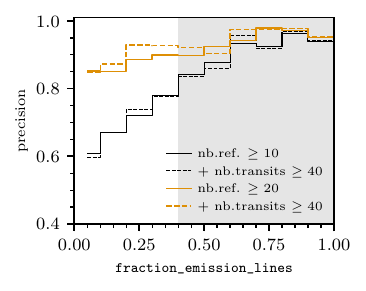}
\caption{Estimated precision as a function of the fraction of epoch spectra, per source, having emission lines. The precision was derived by taking the main SIMBAD object type among targets (flagged ELS by the RVS pipeline) with at least ten (blue curve) or 20 references (orange curve) in their bibliography. The dashed curves show the same distributions after limiting the sample to sources with at least 40 transit spectra (with and without emission). The grey shaded region represents the ranges of fraction values that the pipeline takes into account to invalidate the source radial velocity during the processing.}\label{fig:simbad_fracels}
\end{figure}

{The threshold of $\linktoallsource{all_source_rvs}{fraction_emission_lines} = 0.4$ was set empirically through careful visual inspection of the spectra during validation (Sect.~\ref{sec:flag}).} To assess the precision (i.e. purity) {provided by the adopted threshold} and {the} procedure {used} for identifying strong emission lines in the RVS range, we queried SIMBAD to identify all sources exhibiting at least one epoch spectrum in which emission was detected. From this list, we excluded the ELS used during the training phase. Targets with one of the following main object types (and related types, see description in Table~\ref{tab:otypes}) were considered to show emission and counted among the 'true positives' (TPs): {\tt Em*}, {\tt Er*}, {\tt Y*O}, {\tt Be*}, {\tt Ae*}, {\tt TT*}, {\tt PN}, and {\tt WR*}. Objects with SIMBAD sources having 'e', 'WC', and 'WN' in the spectral-type field were also included in the TP counting. Any other source with SIMBAD bibliography was counted among the {\tt false positives} (FPs). The precision was computed as the ratio of TP to the total number of FP and TP (i.e. $\frac{\mathrm{TP}}{\mathrm{TP}+\mathrm{FP}}$). Fig.~\ref{fig:simbad_fracels} shows how the precision increases with the fraction of spectra in emission, the number of transits per source, and the number of references in SIMBAD. 
{When \linktoallsource{all_source_rvs}{fraction_emission_lines} is} above 0.4, we expect a precision level better than 85\%.

\section{Emission in the BP/RP spectra from the Apsis pipeline}
\label{sec:methods.apsis}

The methods used to identify BP/RP line emissions are found in the ESP-ELS module of Apsis, the \linksubsecap{fig:cu8par_apsis_espels_workflow}{workflow figure} of which is presented in Section 16.3.6.5 of the online documentation. Unlike the CNN classifier in the RVS pipeline, these are only applied on epoch- averaged spectra. Prior to the classification of BP/RP spectra, ESP-ELS measures the pseudo-equivalent width of \halpha\ (\pew, Sect.~\ref{sec:methods:halphapew}). Then it carries out the classification using five random forest classifiers (RFCs). The first two RFCs perform a spectral-type tagging (see the ESP-ELS \linksubsecap{fig:cu8par_apsis_espels_workflow}{workflow figure}). The third RFC (RFC3) estimates the probability, P(\halpha), that H$\alpha$ is in emission. The fourth classifier (RFC4) flags candidate Wolf–Rayet spectra (carbon-rich WC and nitrogen-rich WN) and planetary nebulae (PN). If the target is unlikely to be a WR or a PN, and the spectrum shows a significant probability of H$\alpha$ emission, a fifth classifier (RFC5) assigns one of the following labels: {\tt beStar} (Be star), {\tt HerbigStar} (Herbig Ae/Be star), {\tt TTauri} (T Tauri star), or {\tt RedDwarfEmStar} (active M-dwarf star). {In the following subsections, we describe how \pew\ is measured then describe the training of the RFCs.}

\subsection{\halpha\ pseudo-equivalent width}
\label{sec:methods:halphapew}

The parameters resulting from the measurement of the pseudo-equivalent width of \halpha, \pew, are stored in the \GDRfour\ table \linktoaptab{ap_xp}{, which contains the results obtained by the Apsis pipeline from the analysis of the BP/RP data}. The pseudo-equivalent width is measured on the internally RP spectrum\footnote{{The description of the internally calibrated data is given in \cite{EDR3-DPACP-118}, Sect.~3.4. It implies that the spectrum is not corrected for the instrumental response.}} in a straightforward manner by drawing a linear pseudo-continuum, $F_\mathrm{k}^\mathrm{c}$, between two wavelength bins ($i$ and $j$, covering the domain between 647.0 to 669.4 nm) surrounding the line centre, and by summing the flux, $F_\mathrm{k}$, between these two points:

\begin{equation}
\pew = \sum_{k=i+1}^{j-1} \left( 1 - {F_\mathrm{k} \over F_\mathrm{k}^\mathrm{c}} \right) \Delta\lambda_\mathrm{k}
,\end{equation}

\noindent where $\Delta\lambda_\mathrm{k}$ is the wavelength bin width. The corresponding variance is then expressed as

\begin{equation}
\sigma_{\mathrm{pEW}}^2 = \sum_{l=i+1}^{j-1} \left( {\Delta\lambda_\mathrm{l} \over F_\mathrm{l}^\mathrm{c}} \sum_{k=i+1}^{j-1} {\Delta\lambda_\mathrm{k} \over F_\mathrm{k}^\mathrm{c}} \sigma_{kl} \right)  + \sum_{k=i+1}^{j-1} \left( {{\Delta\lambda_\mathrm{k} F_\mathrm{k}} \over {\left(F_\mathrm{k}^\mathrm{c}\right)^\mathrm{2}}} \sigma_{\mathrm{F^c_k}} \right)^2 
\label{eq:uncertainty}
,\end{equation}

\noindent where $\sigma_{kl}$ is the flux covariance of bins k and l, and $\sigma_{\mathrm{pEW}}$ is the uncertainty on \pew. In practice, we neglected the correlations between two bins, and adopted the following variance on the local pseudo-continuum at bin k:

\begin{equation}
\begin{aligned}
\sigma_\mathrm{F^c_k}^2  &= \Delta\lambda_\mathrm{k}^2 \lambda_\mathrm{k}^2 \sigma_\mathrm{m}^2 + \Delta\lambda_\mathrm{k}^2 \sigma_\mathrm{p}^2\\
\sigma_\mathrm{m}^2  &= {1 \over {\left( \lambda_\mathrm{j} - \lambda_\mathrm{i} \right)^2}} \left\{ {\sigma_\mathrm{i}^2 \over {\Delta\lambda_\mathrm{i}^2}} + {\sigma_\mathrm{j}^2 \over {\Delta\lambda_\mathrm{j}^2}} \right\}\\ 
\sigma_\mathrm{p}^2  &= \sigma_{i}^2 + \lambda_\mathrm{i}^2 \sigma_\mathrm{m}^2,
\end{aligned}
\end{equation}

\noindent where $\sigma_{i}$ and $\sigma_{j}$ are the flux uncertainties in bins $i$ and $j$, respectively. 

The measured values and their uncertainties are stored in the fields \linktoap{ap_xp}{ew_espels_halpha} and \linktoap{ap_xp}{ew_espels_halpha_uncertainty}, respectively. Due to the effective resolving power of the RP passband around \halpha\ and the presence of strong TiO molecular bands in the cooler stars, it did not seem pertinent to change the boundary wavelength bins $\lambda_\mathrm{i}$ and $\lambda_\mathrm{j}$. Therefore, we adopted the same spectral window definition for all stars, regardless of their effective temperature and the morphology of their spectra in the \halpha\ line region.
To facilitate the interpretation of the measurement, particularly for $\teff < 5000~\mathrm{K}$, the same procedure was applied to the simulated spectra \citep{DR4-DPACP-192} used by GSP-Phot to derive the astrophysical parameters. We recorded, in the \linktoap{ap_xp}{ew_espels_halpha_model} field, the value corresponding to the grid point whose astrophysical parameters are closest to those obtained by GSP-Phot \citep{DR3-DPACP-156} prior to post-processing. As no emission is taken into account in the spectral libraries, the \halpha\ residual 

\begin{equation}
\ralpha = \pew - \pew^\mathrm{model} 
\label{eq:residual}
\end{equation}

\noindent can be used to identify the spectra that show hints for line-emission. Note that with these definitions, stars having a negative \pew\ or \ralpha value are ideally expected to show emission lines. In \Gaia\ DR3, \ralpha\ was published instead of \pew\ for cool stars{, with a flag equivalent to \linktoap{ap_xp}{flags_espels_halpha} indicating whether the value accounted for $\pew^\mathrm{model}$ (\linktoap{ap_xp}{flags_espels_halpha} = '1') or not (\linktoap{ap_xp}{flags_espels_halpha} = '0')}. In \Gaia\ DR4, it was decided to retain the results as they are; consequently, \linktoap{ap_xp}{flags_espels_halpha} remains set to '0'.

\subsection{\halpha\ emission probability (RFC3)}
\label{sec:methods:halphaprobability}

The classifier RFC3 was used to estimate the probability that \halpha\ is in emission, P(\halpha). It was trained on simulated internally calibrated RP data covering the 630--750 nm domain. To mimic the presence of emission in the line, we added a Gaussian function to produce an emission feature with a random equivalent width ranging from zero to 100 nm. We fixed the full width at half maxium (FWHM) of the Gaussian function to the distribution mode of measurements made across various classes of ELS.

The synthetic spectra we used to construct the simulations and perform the training are described in \cite{DR4-DPACP-192}. To take into account the impact of noise in the probability computation, the module applies the classifier on 30 versions of the observed spectrum, each with a different noise realisation consistent with the flux uncertainties. The results of all the random forest decision trees were then averaged to provide a single probability.

The impact of the number of trees on the performance metrics of our different RFCs has been analysed while developping the spectral type tagging RFCs. The study showed that their performance reaches a plateau above 60 trees. However, in the present case, we fixed the final number at 100 trees so that the class probabilities would be quantised at 0.01, enabling consistent rounding to two decimals while maintaining an equivalent performance.

\subsection{ELS labelling}
\label{sec:methods:elslabelling}

The ELS-labelling RFCs (RFC4 and RFC5) were trained on observed BP/RP internally calibrated data. These spectra were normalised using a linear pseudo-continuum fitted through the edges of spectral features known to be in emission in the various classes considered \citep[see Fig.\,8 in][]{DR3-DPACP-157}. The origin and size of the reference stars used to train the classifiers are given in Table~\ref{tab:training} for each \linktoap{ap_emission}{classlabel_espels}. Column~2 lists the contractions that we use interchangeably in the text to refer to these labels or classes of stars. Column~3 provides the SIMBAD object types (listed in decreasing order of expected compatibility) assumed to be compatible with the \linktoap{ap_emission}{classlabel_espels}.

About half of the targets in each reference sample were used for training.
For the labelling (RFC5) of Be stars, Herbig Ae/Be stars, T Tauri stars, and active M dwarfs, the BP/RP information was complemented by the astrophysical parameters derived by GSP-Phot. The training of RFC5 was performed independently of the ESP-ELS module (and of RFC3 and RFC4), assuming that all targets would be processed by RFC5. However, in practice, the classifier only processes the objects selected based on the RFC3 output.

The RFC4 classifier was trained on the same data. However, the cleaning criteria applied to remove spectra with spurious features, obvious target cross-matching issues, or emission features too weak (e.g. spectrum dominated by the central star in the case of planetary nebula; energy distribution is too red in the case of WRs) significantly reduced  the variety of spectra available. Therefore, the complete sample of WR and PNe remaining after cleaning was adopted.

\begin{table*}[htbp]
    \centering
    \caption{Origin and size of the training lists.}
    \label{tab:training}
    \begin{tabular}{lcrp{7cm}l}
    \hline\hline
    \linktoap{ap_emission}{classlabel_espels} & cnt. &size & origin & compatible {\tt maintype}\\
    \hline
    {\tt RedDwarfEmStar} & dMe &285 & \cite{2017ApJ...834...85N}&BY*, Er*, Ro*, LM*, Em*, PM*\\
    {\tt TTauri} &TT& 2564 & SIMBAD, {\tt maintype='TT*' \&\& Gmag < 18.3}&TT*, Y*O, Y*?, Or*, Em*, Ir*\\
    {\tt HerbigStar} &HAe& 104 & \cite{2021AA...650A.182G}&Ae*, Y*O, Y*?, Or*, Em*, Be*\\
    {\tt beStar} & Be & 1079 & BESS, \cite{2011AJ....142..149N}&Be*, Em*, HXB, Ir*\\
    {\tt wC} & WC & 95 & Galactic WR catalogue$^\mathrm{(*)}$ (GWRC), \cite{2015wrs..conf...21C}&WR*, PN\\
    {\tt wN} & WN &113 & GWRC&WR*, PN\\
    {\tt PlanetaryNebula} & PN & 23 & {\tt maintype='PN' \&\& Gmag < 18.3}&PN, PN?, WD*, Em*, WR*\\
\hline

    \end{tabular}
    \tablefoot{{Cnt: Contractions used in the paper. Size: size of the training sample. Origin: origin of the subsample of training targets, as well as reference stars. Compatible {\tt maintype}: SIMBAD object types considered compatible with each ESP-ELS class. The types are listed in decreasing approximate order of expected astrophysical compatibility (see description in Table~\ref{tab:otypes}).}\\
(*) \url{http://pacrowther.staff.shef.ac.uk/WRcat/Description.php}}
\end{table*}

\begin{figure}[!htbp]
\centering
\includegraphics[width=0.4\textwidth]{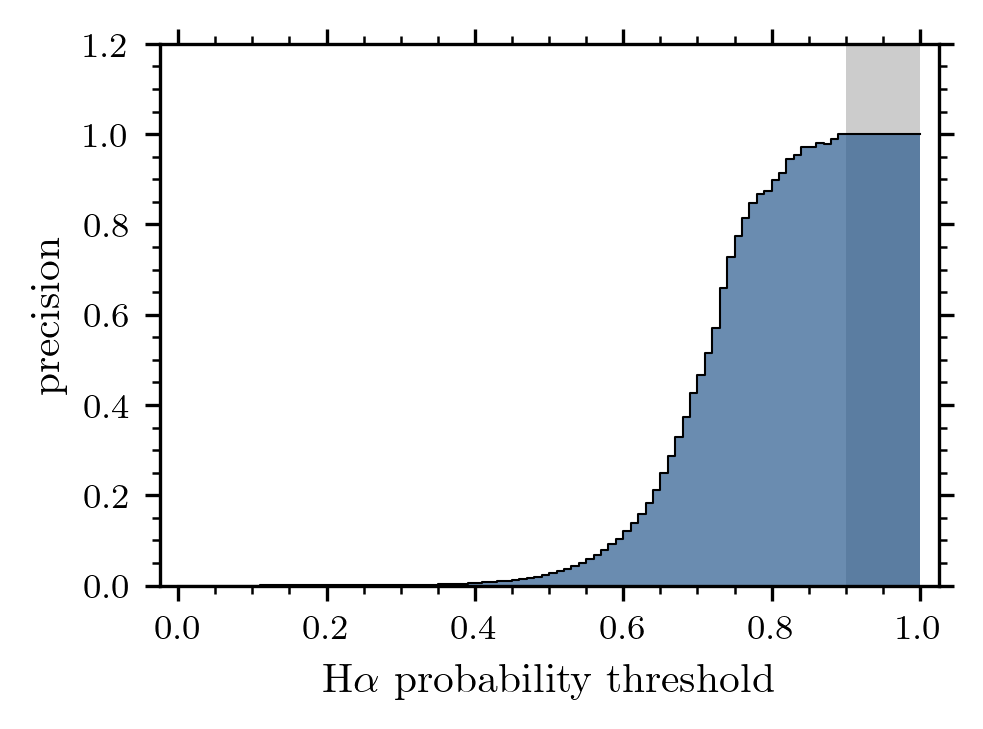}
\caption{H$\alpha$ emission detection precision versus emission probability, as derived by ESP-ELS. The shaded region represents the probability domain explored for ELS labelling.}\label{fig:esp.prec.probability}
\end{figure}

The ESP-ELS module launches RFC5 depending on the value of P(\halpha). To reduce the risk of assigning an ELS class label to stars showing no emission, we favoured purity over completeness, as in the RVS pipeline (Sect.~\ref{sec:frac}). 
Therefore, to estimate the probability threshold above which an object should be considered to have significant H$\alpha$ emission, 
we measured the internal precision of the classifier. Precision is defined as $\frac{\mathrm{TP}}{\mathrm{TP}+\mathrm{FP}}$, 
where TP and FP are the numbers of true and false positives, respectively. 
To evaluate this quantity, we constructed two reference samples using the \ralpha\ measurements: one containing sources with significant H$\alpha$ emission 
and the other containing sources without significant emission.
We randomly selected \num{7641278} targets with \linktoap{ap_xp}{spectraltype_espels} 
set to O, B, A, F, G (as cooler stars tend to have a less accurate \ralpha), and \linktoap{ap_xp}{flags_espels_spectraltype}\,$\le 4$.
The reference samples were defined using the ratio $z_\alpha$ between \ralpha\ and the corresponding \pew\ uncertainty. Sources satisfying $z_\alpha < \tilde{z}\alpha - 3$, where $\tilde{z}\alpha$ is the median of $z_\alpha$, were assumed to show significant emission and included in the ELS reference sample. On the other hand, sources with $z_\alpha > \tilde{z}_\alpha$ were assumed to not show significant emission and included in the non-emission reference sample. Sources falling between these two limits were excluded. Then, we computed the classifier precision for probability thresholds ranging from 0 to 1 in steps of 0.01, by comparing the resulting classifications with the reference samples. Figure~\ref{fig:esp.prec.probability} shows how the \halpha\ classifier precision varies with the probability threshold. In ESP-ELS, we adopted a probability threshold of 0.90, corresponding to an estimated internal precision or purity of 99\%.

\section{Overview and coverage of the results\label{sec:results}}

\begin{figure}[!htbp]
\centering
\includegraphics[width=0.5\textwidth]{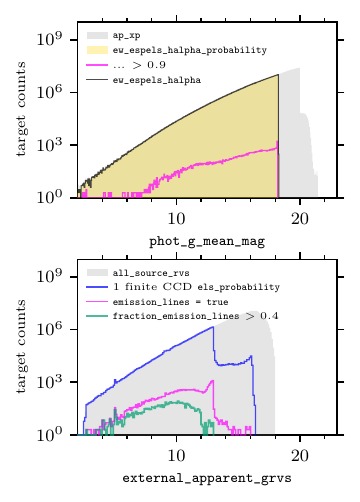}
\caption{Top panel: $G$ magnitude distributions of the entries with a finite value of \linktoap{ap_xp}{ew_espels_halpha_probability} and \linktoap{ap_xp}{ew_espels_halpha} compared to the distribution of all the entries in \fieldName{ap_xp}. {The pink curve shows the magnitude distribution of the sources having $\linktoap{ap_xp}{ew_espels_halpha_probability} > 0.9$.} Bottom panel: \linktoallsource{all_source_rvs}{external_apparent_grvs} distributions of the target counts having at least one finite transit per CCD \linktorv{rvs_epoch_parameters_single}{els_probability} and those having \linktorv{rvs_epoch_parameters_single}{emission_lines} set to \fieldName{true}.}
\label{fig:magdist}
\end{figure}

During the Apsis operations, the ESP-ELS module applied a too restrictive preselection criterion based on the output of DSC \citep{DR4-DPACP-273} which was aimed to avoid processing non-stellar objects. During the validation of the ESP-ELS results, we noticed that this filtering was too conservative and removed a fraction of the emission-line stars. To assess the impact of this issue, a post-operation run was performed and the additional data for 77437 objects, including 3035 sources flagged by the ESP-ELS, were extracted and published separately\footnote{\espissue}. Although, according to the SIMBAD database, about 23\% of this sample consists of non-stellar objects, the initial pre-selection criterion also removed genuine emission-line stars, including 113 Wolf-Rayet stars. Therefore, in what follows, we consider the complete set of ELS flagged by the module. Figure~\ref{fig:magdist} shows the magnitude distributions of the sources for which the RVS and Apsis pipelines provide results.

\subsection{RVS pipeline\label{sec:rvs.pipeline}}

During the RVS dry-runs, because of the increasing number of spurious detections at fainter magnitudes, the decision was taken to estimate the probability, for a spectrum to show emission, only for sources brighter than $\linktoallsource{all_source_rvs}{external_apparent_grvs} = 13$. These spurious detections may still partly explain the increase in the detection counts observed at the magnitude threshold (magenta curve in the lower panel of Fig.~\ref{fig:magdist}). About 94\% of the sources found in this secondary peak ($12 < \linktoallsource{all_source_rvs}{external_apparent_grvs} < 13$) only have 1 or 2 transits showing emission. Among the sources with $\linktoallsource{all_source_rvs}{external_apparent_grvs}\,\le\,13$, \num{18026288} have no transits exhibiting RVS-emission strong enough to be detected by the pipeline. In addition, \num{12164} objects have at least one transit showing emission, including \num{2607} sources with a $\linktoallsource{all_source_rvs}{fraction_emission_lines} > 0.4$. 

\begin{figure}[!htbp]
\centering
\includegraphics[width=1\columnwidth]{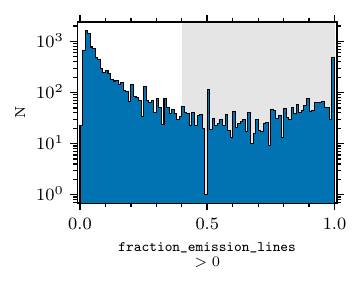}
\caption{Distribution of \linktoallsource{all_source_rvs}{fraction_emission_lines} for the targets with at least one transit showing emission in the RVS. The shaded region shows the domain of values that lead the pipeline to invalidate the RVS main products. }\label{fig:esp.rvs.frac}
\end{figure}

Figure~\ref{fig:esp.rvs.frac} shows the distribution of \fieldName{fraction_emission_\-lines} when at least one transit spectrum shows emission. The discretisation of the distribution, in particular at 0.5, is due to the division at small number of transits.
There is one additional (Gaia DR4 3314312226646863488) star, slightly fainter ($\linktoallsource{all_source_rvs}{external_apparent_grvs}\,=\,13.09375$), with a non-zero \linktoallsource{all_source_rvs}{fraction_emission_lines} value. 
The reason for this occurrence is that when no external magnitude is available ($\linktoallsource{all_source_rvs}{external_apparent_grvs_origin}\,=\,3$, e.g. when no $G$ or $G_\mathrm{RP}$ magnitude value is available), the value on which the selection is based is estimated on board and varies from transit to transit \citep[Sect.~1.2 in ][]{DR4-DPACP-241}. This also explains the distribution tails beyond the magnitude threshold in the lower panel of Fig.~\ref{fig:magdist}. 

\subsection{Apsis pipeline}

\begin{figure*}[!htbp]
\centering
\includegraphics[width=1\textwidth]{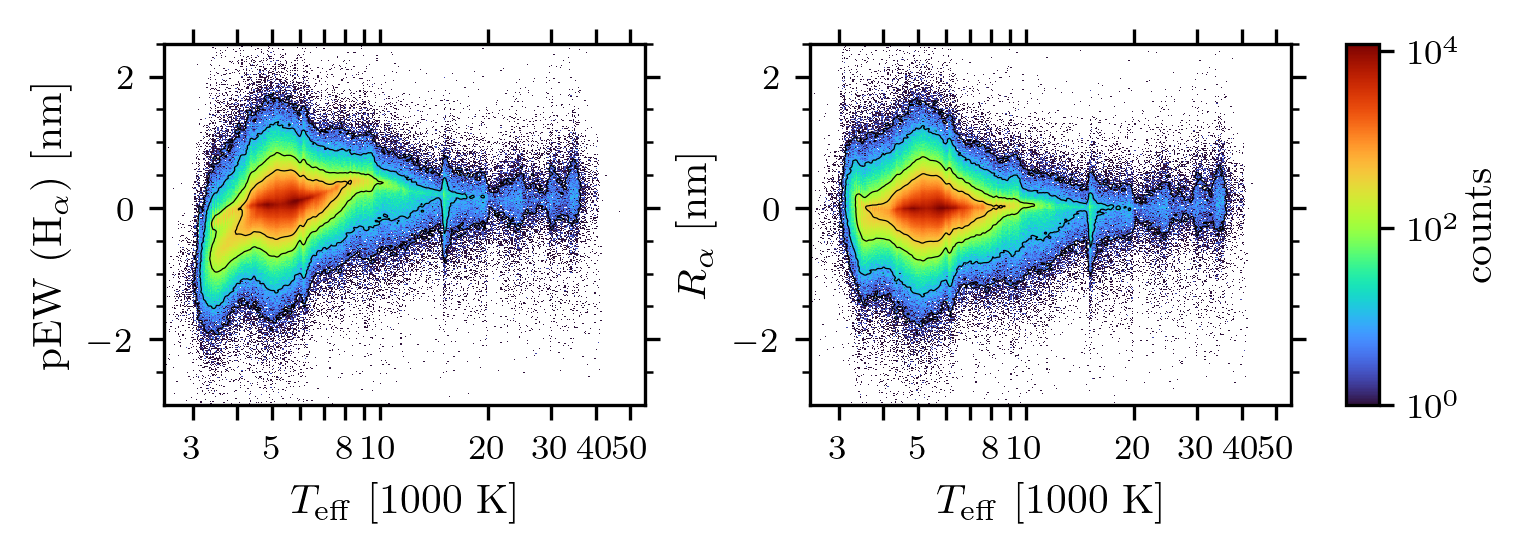}
\caption{Left panel: Distribution of the pseudo-equivalent width of \halpha\ with the effective temperature stored in {\tt gaia\_source} for a random sample of 10 million targets. Negative values are expected when \halpha\ shows emission. The black contour lines connect bins with 2, 10, 100, 400 counts. Right panel: Same  but the model value was subtracted from the pEW.}\label{fig:pew.temperature}
\end{figure*}

\GDRfour\ publishes the \halpha\ pseudo-equivalent width measured in the RP spectrum for \num{343809416} objects brighter than $G = 18.3$, as well as the corresponding photospheric \pew$^\mathrm{model}$\ estimated from synthetic spectra. These spectra do not include emission. 
For about 10 million sources randomly selected in the \linktoaptab{ap_xp} table, we plot in the left panel of Fig.~\ref{fig:pew.temperature} the \pew\ as a function of the effective temperature derived by GSP-Phot. As expected for the equivalent width of the hydrogen lines, \pew\ reaches a maximum between 8000 and 9000\,K, while it tends to zero on both edges of the \teff\ distribution. Due to the blending with molecular bands, the value deviates from zero below 5000\,K following different trends that depend on \logg\ and metallicity. Subtracting the expected photospheric \pew\ (right panel of the same figure) reasonably removes these trends, providing a \ralpha\ distribution centred around zero over the complete \teff\ domain. However, the scatter below 5000\,K remains larger than at higher effective temperature and small offsets are still present.

In the table \linktoaptab{ap_xp}, \num{343965514} values of P(\halpha) are also stored. The difference with the number of \pew\ measurements is due to the lack of corresponding \pew\ model values or to issues with the estimate of the uncertainty (see Eq.~\ref{eq:uncertainty}). The typical probability distribution for different upper $G$ magnitude limits and effective temperature domains is shown in Fig.~\ref{fig:pha.dist}. Its dependence on temperature and magnitude is thought to be caused by template mismatches that vary with \teff\ and \logg\, and to the presence of long-range noise correlations (producing wiggles at low flux regimes) in the sampled internally calibrated spectra \citep{EDR3-DPACP-118}.

When the emission features present in the BP/RP spectra are strong enough to be identified, the algorithm determines the ELS class label, as well as the corresponding probability. Table~\ref{tab:stats.elsclass} provides the number of targets for each \linktoap{ap_emission}{classlabel_espels} and each quality flag (\linktoap{ap_emission}{flags_espels_classlabel}) value.

\begin{table}[ht]
\caption{Target number distribution over the various ELS class label and quality flag values.}
\label{tab:stats.elsclass}
\centering
\setlength{\tabcolsep}{6.5pt} 
\begin{tabular}{l ccccc}
\hline\hline
\noalign{\smallskip}
 & \multicolumn{5}{c}{\linktoap{ap_emission}{flags_espels_classlabel}} \\
\cline{2-6}
\noalign{\smallskip}
\linktoap{ap_emission}{classlabel_espels} & 0 & 1 & 2 & 3 & 4 \\
\hline
\noalign{\smallskip}
RedDwarfEmStar  & 0    & 74   & 579  & 668  & 729  \\ 
TTauri          & 1706 & 2316 & 2452 & 2480 & 2258 \\
HerbigStar      & 20   & 74   & 241  & 841  & 1632 \\
beStar          & 6822 & 6025 & 2954 & 2307 & 1925 \\
wC              & 104  & 22   & 14   & 6    & 8    \\
wN              & 113  & 54   & 20   & 37   & 155  \\
PlanetaryNebula & 3    & 11   & 21   & 4    & 6    \\
\hline
\end{tabular}
\end{table}

\subsection{Spectra of emission-line stars}

One of the many treasures of \Gaia\ DR4 is the publication of the transit and co-added spectra of emission-line stars. Figure~\ref{fig:atlas} shows the BP/RP and RVS spectra of a small number of sources identified by the RVS and/or the Apsis pipelines. It identifies the main spectroscopic features. In the BP/RP spectra, the domain covered by the RVS and the spectral window used to compute \pew\ are also represented by grey and red shades, respectively. To make the spectra easier to interpret, we divided the internally calibrated BP/RP spectra (which are used throughout the Apsis processing) by the mean response function of the corresponding passbands. On the left-hand side of the figure, we provide the \Gaia\ source ID (in blue), the \linktoap{ap_emission}{classlabel_espels} (and corresponding quality assessment), and the main object type or spectral type found in the SIMBAD database.

\section{Discussion \label{sec:discussion}}

\subsection{\halpha\ pseudo-equivalent width}

\begin{figure}[htbp]
\centering
\includegraphics[width=0.45\textwidth]{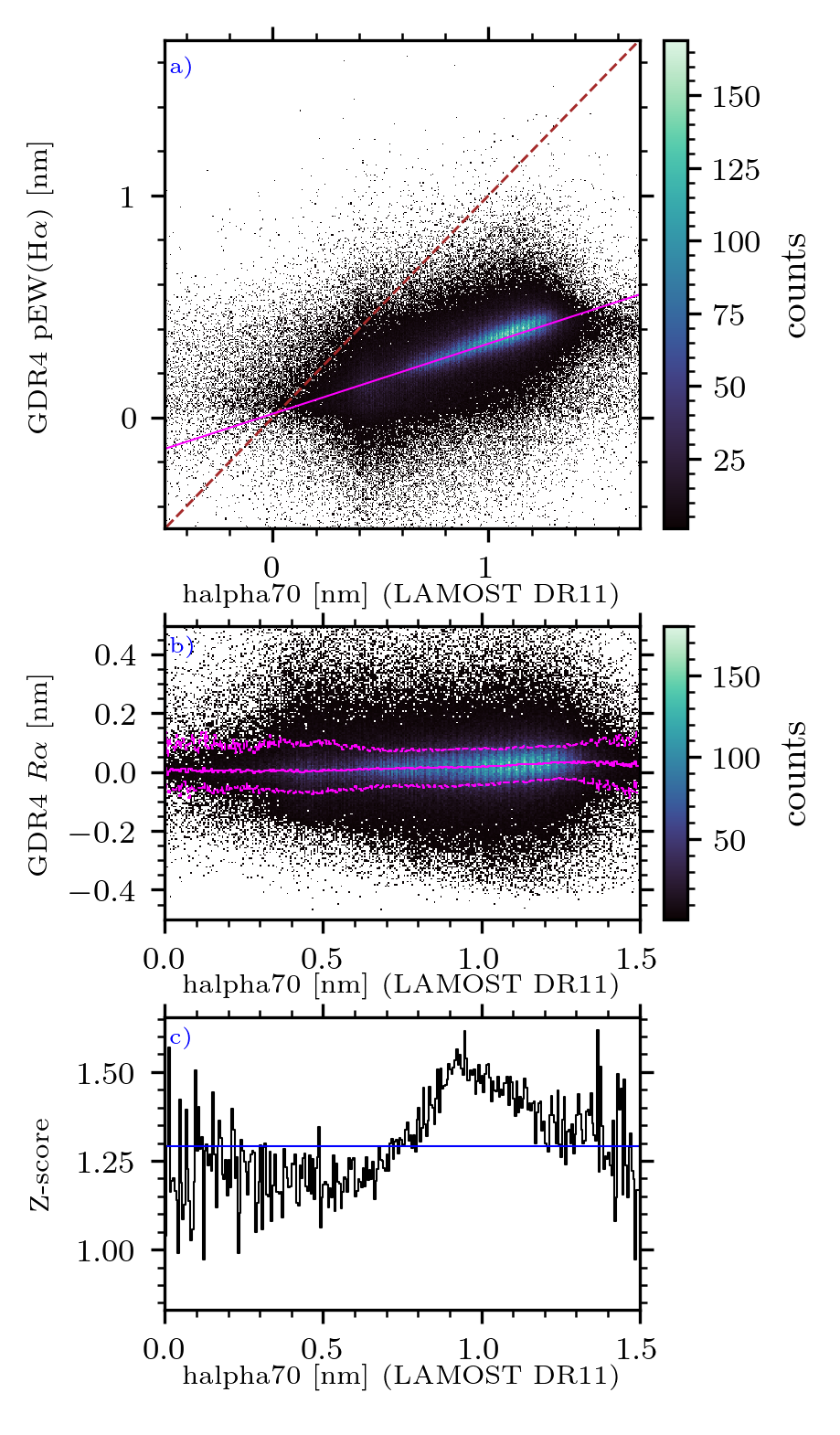}
\caption{\pew, \ralpha, and uncertainty behaviour with the LAMOST equivalent width. Panel (a): \pew\ compared to the LAMOST DR11 {\tt halpha70} index. The identity relation is represented by the brown broken line, while the linear fit through the data is shown by the magenta line. Panel (b): Distribution of \ralpha\ with {\tt halpha70} for targets with a positive (no emission) {\tt halpha70} and \pew. The median and interquantile range (IQR; 15 - 85 \%) is represented by magenta solid and broken lines, respectively. Panel (c): Distribution of the normalised \ralpha\ or Z-score half IQR with {\tt halpha70}. Its median value is represented by the blue horizontal line.}\label{fig:zscore}
\end{figure}

Figure~\ref{fig:zscore} compares the \pew\ measurements with the {\tt halpha70} equivalent widths (\halpha\ equivalent width measured in a 70-\AA\ window) published in the LAMOST \citep{Luo_2015, 2026yCat.5162....0L} DR11 LRS Line-Index Catalogue of A-Type Stars. As seen in the upper panel of the figure, the \pew\ is significantly underestimated because of the proximity of the steep drop in RP efficiency in the blue wing of \halpha, the effective spectral resolution of the passband, and the limited spectral window adopted. The linear relation we derive between the two sets of measurements is defined by

\begin{equation}
\begin{aligned}
    {\tt halpha70} &= (3.16696 \pm 0.00130) \times \pew \\ 
    &+ (0.05374 \pm 0.00041) \\
    R^2 &= 0.67361,
\end{aligned}
\end{equation}
\noindent where $R^2$ is the coefficient of determination or the fraction of the \pew\ variance consistent with the model.
When keeping only the measurements that are positive in both surveys (i.e. showing no \halpha\ emission), we expect $\ralpha=0$ and, ideally, the scatter around zero should reflect the uncertainty on \pew\ due to random errors (Fig.~\ref{fig:zscore}b). Therefore, to estimate the robustness of the uncertainties on \pew, we computed the Z-score as being half the interquantile range (between the 15th and 85th percentiles) of the distribution of $\frac{\ralpha}{\sigma_\mathrm{pEW}}$. To mitigate the impact of template mismatch, and assuming that the strength of the \halpha\ line is representative of the effective temperature, we computed the Z-score in {\tt halpha70} bins taking into account the distribution median (Fig.~\ref{fig:zscore}b). In the A-type temperature domain, where the absorption in \halpha\ is highest (i.e. {\tt halpha70} and \pew\ are highest) and therefore more sensitive to template mismatches, the Z-score is relatively stable, with a median value of 1.29, suggesting that the uncertainties may be slightly underestimated.

\begin{figure}[htbp]
\centering
\includegraphics[width=0.5\textwidth]{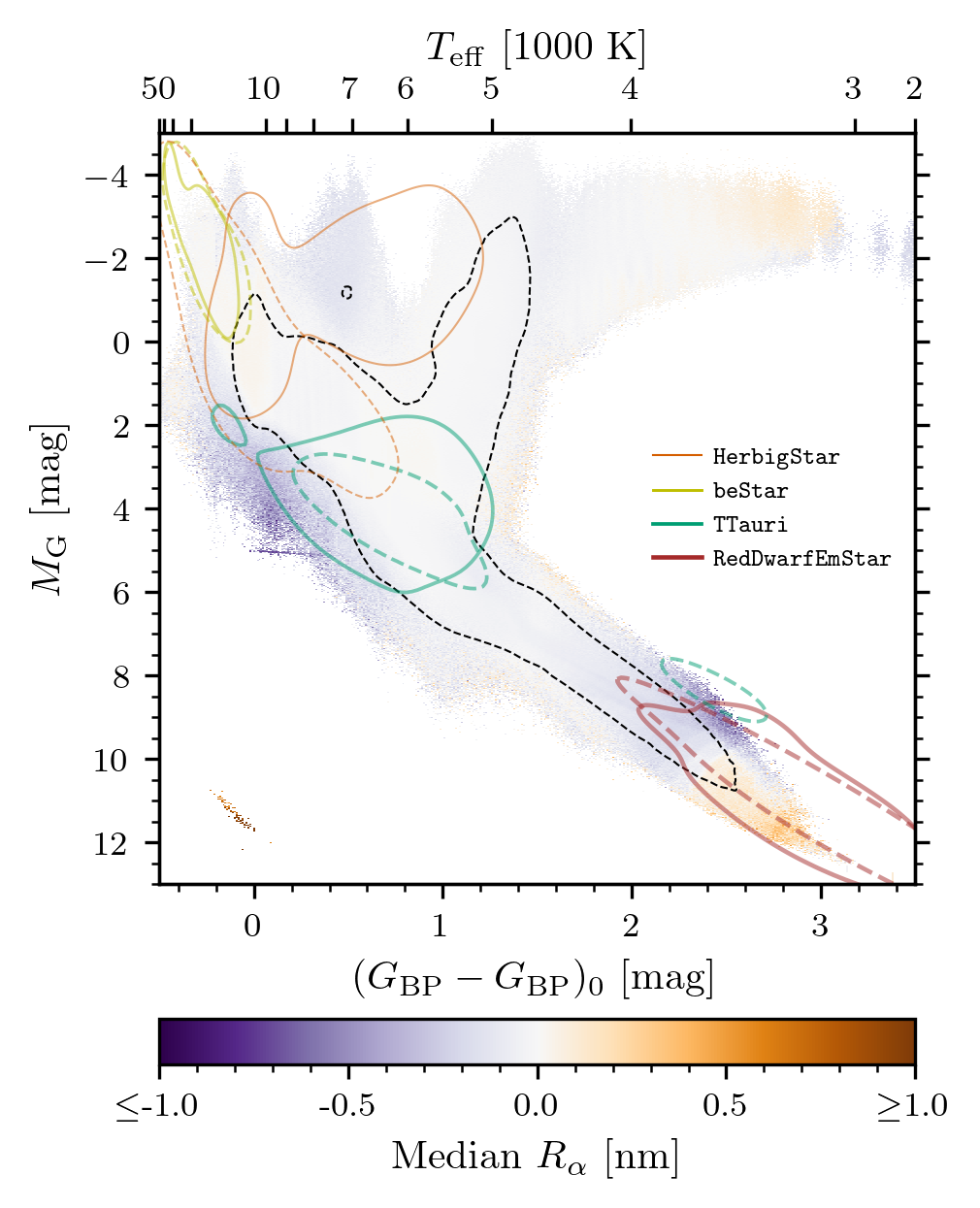}
\caption{Distribution of the median \pew\ residuals ($R_\mathrm{\alpha}$) in the colour magnitude diagram. Interstellar extinction and reddening estimates are taken from the \linktoaptab{ap_xp} table. The diagram includes sources with a finite value of \pew\ ($G < 18.3$) and a parallax such that $\varpi/\sigma_\varpi>3$. The bins count at least 10 targets each. The dashed black contour line gathers 95\% of the sources. The colour contour lines gather 95\% of the objects belonging to a RFC5 \linktoap{ap_emission}{classlabel_espels}, and with $\linktoap{ap_emission}{flags_espels_classlabel} < 4$. The dashed colour contour lines are the equivalent lines for the sources found in the reference datasets (Table~\ref{tab:training}, see the column named 'origin'). 
}\label{fig:elscmd}
\end{figure}

The accuracy of the \ralpha\ also depends on how well the synthetic spectra represent the observations. To investigate how the offsets vary with the astrophysical parameters derived by GSP-Phot, we plotted the \ralpha\ median in a de-reddened colour-magnitude diagram (Fig.~\ref{fig:elscmd}). Ideally, the diagram should be dominated by light-grey ($\ralpha \sim 0$) or white (empty bins) colours. Purple indicates negative \ralpha\ values, which may be associated with H$\alpha$ emission, while gold indicates positive values, suggesting systematic offsets due to template mismatches. Offsets are observed in the M-star and ultracool-star temperature domains, where the sign of the median \ralpha\ changes around $(G_\mathrm{BP}-G_\mathrm{RP})_\mathrm{0}\sim2.5$. Non-zero values are also seen at the edges of the most populated regions of the diagram. These disagreements may be due to emission stars and to the synthetic spectra and evolutionary models considered not being adapted to certain extreme types of stars (pre-main-sequence stars, white dwarfs, etc.).

\subsection{Probability of H$\alpha$ showing emission}

The module ESP-ELS uses the value of P(\halpha) to decide whether to proceed with RFC5 to assign the labels {\tt RedDwarfEmStar}, {\tt TTauri}, {\tt HerbigStar}, and {\tt beStar}. Figure~\ref{fig:prob.pew} shows the distribution of P(\halpha) (left panels) for the samples of reference stars cited in Table~\ref{tab:training}. A single probability threshold value (Sect.~\ref{sec:methods:elslabelling} and Fig.~\ref{fig:esp.prec.probability}) was used, whatever the \teff\ value. It allowed us to flag 1\%, 9\%, 28\%, and 32\% of the {\tt RedDwarfEmStar}, {\tt TTauri}, {\tt HerbigStar}, and {\tt beStar} reference samples, respectively. In the right-hand panels of Fig.~\ref{fig:prob.pew}, the \pew\ distributions are plotted for all the reference stars (blue histogram), for those having a value P(\halpha)~$> 0.9$ (orange), and for all the sources labelled by RFC5 (black step function). In terms of pseudo-equivalent width, this implies an approximate detection limit of $\pew \lesssim -0.5$~nm (i.e. this estimate based on the difference between the blue and orange histograms) in A, B, and O-type stars (i.e. {\tt HerbigStar}, {\tt beStar}) and $\pew \lesssim -1$~nm in cooler stars (i.e. {\tt RedDwarfEmStar}, {\tt TTauri}).

\subsection{Comparison of the RVS and BP/RP samples of emission-line stars}

In this subsection, we assume that an object with at least one epoch spectrum showing emission ($\linktorv{rvs_epoch_parameters_single}{emission_lines} =${\tt true}) or a non-null \linktoap{ap_emission}{classlabel_espels} is an ELS. From there, we define three ELS samples: sources detected by the Apsis pipeline only, those only detected by the RVS pipeline, or by both. Figure~\ref{fig:overlap.mag} compares the corresponding distributions of the $G$ magnitude, colour, \halpha\ probability, and pseudo equivalent width. 
In total, \num{2132} sources have been detected by both pipelines. These objects are brighter than $G=13$, tend to have less reddened colours than those only detected by one module, their \ralpha\ is negative, and $P(\mathrm{H}\alpha$) is larger than 0.5. 
The RVS-only sample gathers \num{10033} objects. Their BP/RP spectra tend to have an \ralpha\ distribution centred at zero. The largest sample of \num{34549} sources consists of targets only identified by the ESP-ELS module (Apsis pipeline). About three quarters of these objects are fainter than magnitude $G=13$, and are beyond the reach of the dedicated RVS algorithm. The brighter ones are showing weaker \halpha\ emission (dashed blue line in Fig.~\ref{fig:overlap.mag}d). Emission-line stars with $\mathrm{P}(\halpha) < 0.9$ in the Apsis-only and Apsis+RVS samples were labelled as WR stars or PNe by the RFC4 classifier and were therefore not processed further by RFC5.

\subsubsection{The RVS sample}

\begin{figure}[htbp]
\centering
\includegraphics[width=0.5\textwidth]{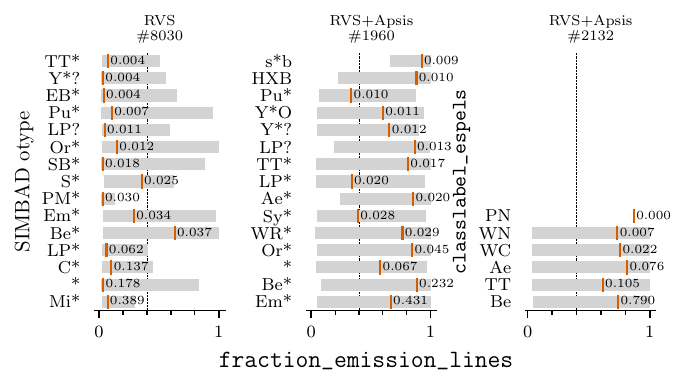}
\caption{Distribution of the fraction of epoch spectra detected in emission, by stellar class. For each class, the box ranges from the 5$^\mathrm{th}$ to the 95$^\mathrm{th}$
percentile of the \linktoallsource{all_source_rvs}{fraction_emission_lines} distribution. The vertical orange line represents the median value, while the number in each plot gives the fraction of objects counted for a given class. Stellar classes/object types are taken from SIMBAD (up to the 15 most frequent main object types, panels 1 and 2), and from Apsis (panel 3). Panels 2 and 3 show the distributions for the stars detected in emission by both pipelines (RVS+Apsis), while panel 1 shows the distributions for stars detected only by the RVS pipeline. The classes are ordered by decreasing number of stars from top to bottom. A description of the SIMBAD otypes is given in Table~\ref{tab:otypes}.}\label{fig:otypes}
\end{figure}

Figure~\ref{fig:otypes} presents the distributions of the SIMBAD main object type \citep[otype,][]{2020ASPC..522..105O} and \linktoap{ap_xp}{classlabel_espels}, with box plots showing the spread of \linktoallsource{all_source_rvs}{fraction_emission_lines} for each object type or \linktoap{ap_xp}{classlabel_espels}. In the RVS+Apsis sample, the sources generally have more than 40\% of their epoch spectra showing emission and are sources either known for being Be stars in SIMBAD or candidate Be stars according to ESP-ELS. Emission-line stars only flagged by the RVS pipeline seem more variable, with fewer than 40\% of the spectra showing emission. A significant fraction are currently known for being carbon stars or Mira stars in SIMBAD. Relying on the Apsis results, we count 1419 good carbon stars candidates (see the query used in Listing~\ref{lst:agbc}) in the RVS sample, among which 126 have $\linktoallsource{all_source_rvs}{fraction_emission_lines} > 0.4$.

\begin{figure}[htbp]
\centering
\includegraphics[width=0.5\textwidth]{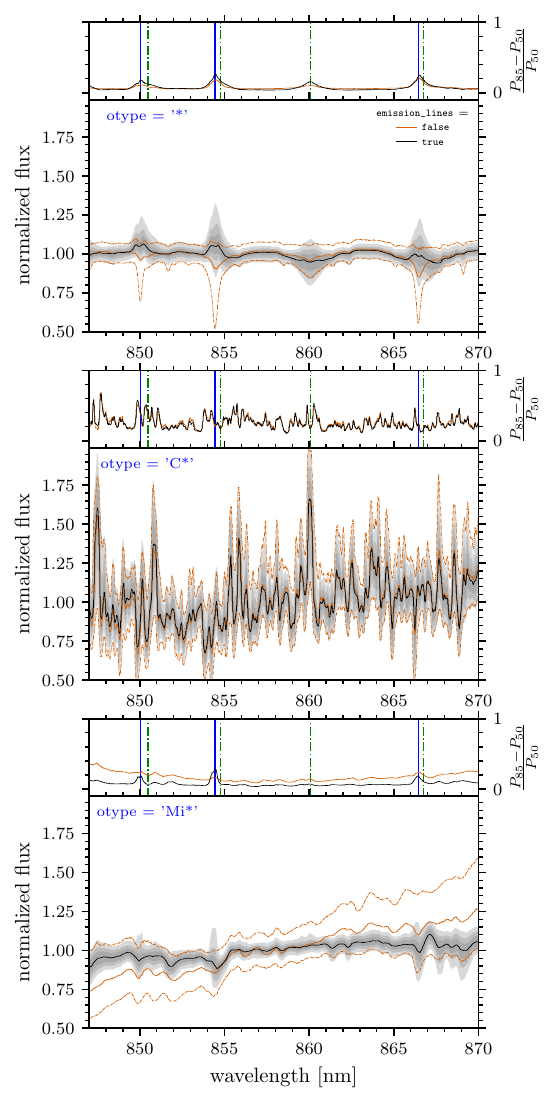}
\caption{Medians and percentiles of epoch spectra with $\linktorv{rvs_epoch_parameters_single}{emission_lines} = \mathrm{true}$ for the RVS-only sample (Fig.~\ref{fig:otypes}) of objects having a SIMBAD main object type (otype) equal to `*', `C*', and `Mi*'.
In the lower subpanels, grey shading shows the percentiles of the flux in each bin at 15, 25, 35, 65, 75, and 85. The black line represents the median spectrum. In the upper subpanels, the inter-percentile range ($P_\mathrm{85} - P_\mathrm{15}$) is divided by the median as a function of wavelength. The expected laboratory vacuum wavelength of the calcium triplet and Paschen lines is shown with blue full and green dash-dot vertical lines, respectively.}\label{fig:meandisp}
\end{figure}

The RVS CNN classifier is known to be easily fooled by the noise and the complex structures produced by molecular band blends seen in the RVS spectrum of carbon stars. Therefore, in order to have a statistical overview of the spectra that were flagged for showing emission, we stacked the corresponding epoch spectra according to their SIMBAD object type. Then, we computed the median and percentiles in each stack, as shown in Fig.~\ref{fig:meandisp} for `*', `C*', and `Mi*' (black curves and shaded regions). 
For comparison purposes, the same operation was performed with the epoch spectra that have $\linktorv{rvs_epoch_parameters_single}{emission_lines} =$~{\tt false} (dark orange curves in Fig.~\ref{fig:meandisp}). The scatter in these plots can be interpreted mainly as the combined effect of: differences in astrophysical parameters, radial velocity uncertainties and differences (epoch spectra were placed in the Solar barycentric reference frame), and emission in the CaT or Paschen lines. 
In the case of the SIMBAD carbon stars (otype='C*'), the scatter above the median spectrum is identical, whether the spectra were flagged or not for emission. Therefore, most of the emission detections in this class can be considered as false positives. 
The conclusion is different for the other two object types. The median spectrum of the emission-flagged `*' stack shows clear emission centred on the CaT and Paschen lines compared to the unflagged comparison stack (orange), which likely still contains spectra with weaker undetected emission. In the `Mi*' spectra, the relative positive scatter (upper panel of the otype = 'Mi*' subplot) is similar in both stacks, except at the expected positions of the CaT lines, where emission was flagged by the RVS pipeline. 

\subsubsection{The Apsis sample}

\begin{figure}[htbp]
\centering
\includegraphics[width=0.35\textwidth]{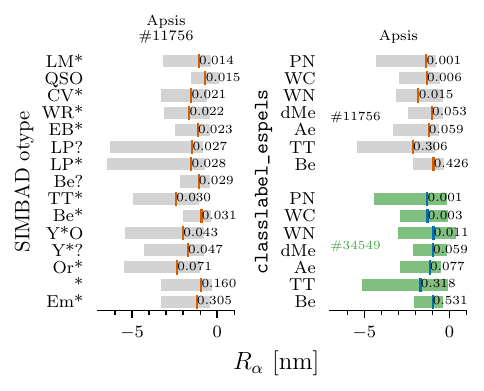}
\caption{Distribution of the SIMBAD object types (left panel) and ESP-ELS class label (right panel) in the sample of ELS only detected by Apsis. The same conventions are used as in Fig.~\ref{fig:otypes}, except that the boxes give the central range of \ralpha\ values observed in 90\% of the sources of a given class. Right panel: Two box plots are shown. The upper one only considers the sources found in the left panel, the lower plot, in green, includes all objects not overlapping with the RVS sample. A description of the SIMBAD otypes is given in Table~\ref{tab:otypes}.}\label{fig:elsclass}
\end{figure}

In the Apsis-only sample, most targets have a generic SIMBAD object type `Em*' or are associated with young stellar objects (see left panel of Fig.~\ref{fig:elsclass}; object types `Or*', `Y*?', `Y*O', and `TT*'). For the same sample, the \linktoap{ap_emission}{classlabel_espels} values are dominated by the {\tt beStar} class (right panel, upper box plot). This is consistent with the fact that more than half of the stars labelled `Em*' in SIMBAD have \fieldName{gaia_source} $\linktomainsource{gaia_source}{teff}>\num{10000}$~K and \linktomainsource{gaia_source}{logg} values typical of main-sequence stars. 

The same conclusion remains valid when considering all the Apsis ELS (right panel of the same figure, green box plot). Taking into account all targets having a non-empty \linktoap{ap_emission}{classlabel_espels}, we provide in Fig.~\ref{fig:otype.distribution.espels} the distribution of SIMBAD object types, when available, for each label and each quality flag value. For the {\tt beStar}, and {\tt TTauri} labels, the classification agrees fairly well with the SIMBAD object types (see the assumed compatible {\tt otypes} in Table~\ref{tab:training}) for the higher-quality flag values ($\linktoap{ap_emission}{flags_espels_classlabel} \le 2$). The {\tt HerbigStar} label becomes less reliable when $\linktoap{ap_emission}{flags_espels_classlabel} \ge 2$, when the occurrence of long period variables (`LP*', `LP?') {becomes} more significant. 
The {\tt GaiaXPy} package \citep{DR4-DPACP-311} was used to prepare the BP/RP spectra of the targets.
Figure~\ref{fig:lpherbig} shows 10 BP/RP spectra randomly taken among the {\tt LP*} source, as well as the median spectrum of all these stars. 
It confirms their \halpha\ emissive nature, but not the label provided by the module as these are known long period variable stars ({\tt LP*}).
These red giants are seen in the Kiel diagram shown in Fig.~\ref{fig:kiel.els}e, and are nearly absent from the reference sample (Fig.~\ref{fig:kiel.els}f). 

Only four active M dwarf stars from our reference list (Table~\ref{tab:training}) had a high enough P(\halpha) and received a label. The panel (a) of Fig.~\ref{fig:prob.pew} presents the probability distribution for M dwarfs showing no emission \citep{2017ApJ...834...85N}. The distribution mainly peaks around 0, and provides some indication that a lower threshold (e.g. 0.8) could improve the results. 

Emission-line stars classified with RFC5 have their labels set by considering the emission features and the astrophysical parameters provided by GSP-Phot. Figure~\ref{fig:kiel.els} presents the distribution of \teff\ and \logg\ in the Kiel diagram for each class and compares it with what is found in the reference samples (Table~\ref{tab:training}, column `Origin'). 
Furthermore, in Fig.~\ref{fig:elscmd}, we show the location of 95\% of the members of these classes in the de-reddened colour-magnitude diagram. Interstellar extinction and reddening estimates adopted to construct the plot are those from table \linktoaptab{ap_xp}. Similarly, on the same figure, we plot with dashed lines the area occupied by 95\% of the known representatives of each class (i.e. Table~\ref{tab:training}, column `Origin'). The location of the objects labelled {\tt RedDwarfEmStar} and {\tt beStar} is consistent with the one of the reference sample. This is less the case for the pre-main-sequence (PMS) stars. A fraction of the {\tt HerbigStar} sources have absolute magnitudes brighter than expected. These are due to the misclassified red giant stars seen in the Kiel diagram (Fig.~\ref{fig:kiel.els}e) with $\linktoap{ap_emission}{flags_espels_classlabel} \ge 2$. Furthermore, there are fewer candidate Herbig Be stars in the ESP-ELS sample than in the reference sample and their contour line in the {colour--magnitude diagram (CMD)} extends to hotter temperatures. Usually, the candidate {\tt TTauri} sources occupy the same region in the CMD as the majority of the reference targets, but their distribution shows a gap at $1 < (G_\mathrm{RP}-G_\mathrm{BP})_\mathrm{0} < 2$ (i.e. \teff~$\sim$4000 - 5000 K). The same trend is reported by \citet{DR4-DPACP-278}. We relate this to the emission and the nature of the circumstellar material surrounding PMS stars that may affect the parameters derived by GSP-Phot by amplifying possible temperature/extinction degeneracies. Additionally, GSP-Phot uses evolutionary tracks that do not include the pre-main sequence and therefore provides a best fit based on post-ZAMS {(ZAMS: zero-age main sequence)} tracks. This may explain why certain features in the Kiel diagrams reproduce the limits of the grid of evolutionary models and of synthetic spectra (Fig.~\ref{fig:kiel.els}c and Fig.~\ref{fig:kiel.els}d).

\begin{figure}[htbp]
\centering
\includegraphics[width=0.5\textwidth]{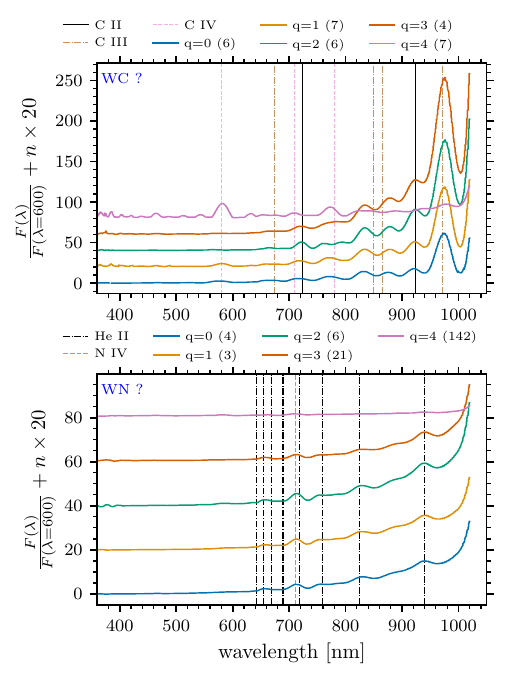}
\caption{Mean \linktorvtab{xp_continuous_mean_spectrum} computed for each \linktoap{ap_emission}{flags_espels_classlabel} value (i.e. the q parameter in the legend with the number of spectra taken into account between brackets) for candidate WC (upper panel) and WN (lower panel) stars not found in either SIMBAD or GWRC. The line identifications (vertical lines; see legend) are taken from \citet{1990ApJ...354..359C} and \citet{1989A&AS...81..353V}.}\label{fig:wr.means}
\end{figure}

The classifier RFC4 of ESP-ELS identified 533 candidate Wolf-Rayet stars (types WC and WN). A small fraction of these are seen towards the LMC (7 WC and 48 WN). Figure~\ref{fig:wr.mag} presents the magnitude and colour distributions of the sample (orange curves). For comparison purposes, we constructed a reference sample of known WR stars based on SIMBAD's main object type ('WR*') and on the GWRC catalogue which was cross matched with the \Gaia\ DR4 catalogue (within a 1-arcsec radius). It provided a list of 1560 WR stars which magnitude/colour distributions are plotted in the same figure (blue curves). More than half of these are fainter than 18.3 and beyond the reach of the ESP-ELS module, while 326 (124 WC and 202 WN) are in common (green curves). Most candidate WR stars which are only found in the ESP-ELS sample (30 WC and 177 WN) are red objects (black curves, panel b). Figure~\ref{fig:wr.means} shows the BP/RP spectra of these objects averaged for each value of \linktoap{ap_emission}{flags_espels_classlabel}. The mean spectra confirm the presence of red objects exhibiting spectral features of WC and WN stars. On the other hand, 7 candidate 'WR*' stars are brighter than $G = 12$. According to SIMBAD, one is classified as a planetary nebula with a [WC]-type central star, and three are known cataclysmic variable or high-mass X-ray binaries. The BP/RP and RVS spectra of the 3 remaining objects are consistent with those of the cataclysmic variables. A total of 408 known WR with $G < 18.3$ have not been recognized by ESP-ELS. These are mainly stars with weak BP/RP spectral features, sometimes deformed by correlated noise patterns, and spectral energy distributions similar to those of hot stars.

\begin{figure}[htbp]
\centering
\includegraphics[width=0.45\textwidth]{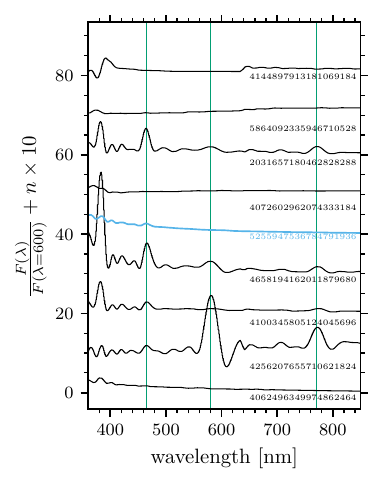}
\caption{BP/RP spectrum of the candidate PN flagged by ESP-ELS but not present in the SIMBAD database. The exception is \Gaia\ DR4 5255947536784791936 (cyan thicker curve), which main object type is 'HS?'. The position of 3 \ion{C}{iv} spectral lines is indicated by the green vertical lines.}\label{fig:pn}
\end{figure}

In total 45 sources were flagged {\tt PlanetaryNebula} by the RFC4 classifier, among which 21 belong to the training sample. Among the remaining spectra, 15 have an entry in the SIMBAD database: 8 as `PN' or `PN?', 6 as `WR*', and one `HS?'. Figure~\ref{fig:pn} shows the BP/RP spectra of the remaining sources. At least half of these seem to belong to [WC] planetary nebula showing significant \ion{C}{iv} emission. 

A straightforward cross-match, without applying any filtering, with the results of the \Gaia\ variability pipeline can provide additional insight into the nature of the ESP-ELS candidate emission-line stars \citep[e.g.][]{DR4-DPACP-244, DR4-DPACP-258}. The variability classes broadly support the classification for certain classes, with 24\% of the {\tt beStar} candidates classified as 'BE|GCAS' ($\gamma$~Cas type variability) variables, 42\% of the {\tt TTauri} candidates as 'YSO' (young stellar object) variables, and 64\% and 44\% of the {\tt wC} and {\tt wN} candidates as 'WR' (Wolf-Rayet) variables, respectively. On the other hand, the classification of 31\% of the {\tt HerbigStar} candidates as long-period variables (LPVs) confirms the significant contamination of the class by evolved stars. 

\subsection{Spatial distribution of the emission-line stars\label{sec:spatial}}

{Figure~\ref{fig:galactic.distributions} shows the spatial distribution of the ELS identified by the RVS and ESP-ELS modules in a Mollweide projection of Galactic coordinates. Panels (a) to (f) present the distributions as a function of \linktoap{ap_emission}{classlabel_espels}. Panels (g)-(h) show that the stars having at least one RVS spectrum exhibiting emission, but for which emission is detected in a smaller fraction of the transits (or epochs), are more dispersed around the Galactic plane than those with $\linktoallsource{all_source_rvs}{fraction_emission_lines} > 0.4$. This sample is indeed dominated by older AGB stars, among which carbon stars are expected to represent false positives of the classifier, while Mira stars can genuinely show emission in at least the CaT lines at certain epochs. By performing a rapid visual inspection of the RVS spectra flagged for emission, we further divided the RVS ELS sample into two phenomenological groups: one where mainly CaT emission is identified (Panel j), and one containing objects mainly showing Paschen-line emission (Panel i). The spatial distribution of the latter presents similarities with that of the {\tt beStar} sample (Panel d), suggesting that this group is dominated by Be stars. This is also suggested by the distributions of SIMBAD main object types in Fig.\,\ref{fig:otypes}.
}

\subsection{Flagging and invalidation of the RVS output\label{sec:flag}}

The decision was taken to invalidate the epoch and source radial velocities when more than 40\% ($\linktoallsource{all_source_rvs}{fraction_emission_lines} > 0.4$) of the epoch spectra were flagged for emission. This threshold value was adopted during the dry-run validations. It aims at limiting the RVS pipeline to handle epoch spectra showing emission and to limit the number of false positives and corresponds to the beginning of a plateau in the distribution of \linktoallsource{all_source_rvs}{fraction_emission_lines} (Fig.~\ref{fig:esp.rvs.frac}). In these cases, bit 3 of \linktoallsource{all_source_rvs}{rv_invalid_reason} was set for \num{2607} sources. This list was extended during the post-processing by relaxing in some cases the criteria to flag the spectra for showing strong line-emission and by visually inspecting the spectra of outliers.  This resulted in a total number of \num{9561} of objects with bit 3 of \linktoallsource{all_source_rvs}{rv_invalid_reason} set. All the RVS-related measurements resulting from the analysis of these spectra were removed from the archive at epoch and source levels during the post-processing.

\section{Conclusions \label{sec:conclusions}}

In this paper, we present the \GDRfour\ archive fields produced by the CNN used by the RVS pipeline to flag strong line emission and by the ESP-ELS module of Apsis (Table~\ref{tab:products}). {These two algorithms each identify their own sample of candidate emission-line stars.}

The classification performed by the ESP-ELS module is limited by the fact that only seven types of emission-line objects are considered. As a consequence, the resulting classes are contaminated by emission-line objects that are not taken into account in the classification scheme. This is the case, for example, for the {\tt HerbigStar} class, which is contaminated by LPVs showing H$\alpha$ emission. Confusion can also occur between the classes considered by ESP-ELS when they occupy overlapping regions of the parameter space. In particular, Herbig Be stars can be confused with classical Be stars, while T Tauri stars overlap with both Herbig stars and active M dwarfs.

In addition to the probability of H$\alpha$ showing emission, ESP-ELS provides an estimate of the pseudo-equivalent width of \halpha, as well as the corresponding value computed from synthetic spectra adopting the GSP-Phot APs. The residual, R$\alpha$ (Eq.~\ref{eq:residual}), can be used to probe for emission in the \halpha\ spectral window at $\teff > 5000~\mathrm{K}$. Due to template mismatches, the residual becomes less reliable at lower temperatures and would require AP-dependent empirical corrections to be useful for detecting \halpha\ emission in K- and M-type stars.

Despite these limitations, it should be kept in mind that \GDRfour\ provides a unique resource to analyse  emission-line stars. The combination of BP/RP and RVS spectra allows emission to be identified in overlapping wavelength domains but complementary spectral resolutions. For the brightest objects, the RVS epoch spectra additionally provide information on the variability of the emission. Combined with all the additional information provided by \Gaia, these data offer the opportunity to address questions related to the origin, dynamics and physics of the circumstellar environments in an unprecedented way.

\begin{acknowledgements}
This paper presents results from the European Space Agency (ESA) space mission \Gaia. \Gaia\ data are being processed by the {\Gaia} Data Processing and Analysis Consortium (DPAC). Funding for the DPAC is provided by national institutions, in particular the institutions participating in the {\Gaia} Multilateral Agreement (MLA). The {\Gaia} mission website is \url{https://www.cosmos.esa.int/gaia}. The {\Gaia} archive website is \url{https://archives.esac.esa.int/gaia}. The detailed list of acknowledgements for the {\Gaia} mission and data processing can be found in \citet{DR4-DPACP-297} and at \url{https://gea.esac.esa.int/archive/documentation/GDR4/Miscellaneous/sec_acknowl}. Instructions for how to acknowledge the use of {\Gaia} data are given at \url{https://www.cosmos.esa.int/web/gaia-users/credits}.

The authors thank A.Jonckheere, C.Martayan and C.Neiner for their contributions to the ELS related work in the RVS pipelines and/or ESP-ELS/HS modules.

This work has used the following software products:
Matplotlib \citep[][\url{https://matplotlib.org}]{Hunter:2007},
SciPy \citep[][\url{https://www.scipy.org}]{2020SciPy-NMeth}, and
NumPy \citep[][\url{https://numpy.org}]{harris2020array}, pandas \citep{reback2020pandas}, Jupyter \citep{kluyver2016jupyter}.  
The authors used LAMOST data. Guoshoujing Telescope (the Large Sky Area Multi-Object Fiber Spectroscopic Telescope, LAMOST) is a National Major Scientific Project built by the Chinese Academy of Sciences. Funding for the project has been provided by the National Development and Reform Commission. LAMOST is operated and managed by the National Astronomical Observatories, Chinese Academy of Sciences.

This research made use of various databases: the SIMBAD database, the Vizier catalogue access, and the cross-match services provided by CDS, Strasbourg, France; the BeSS database, operated at LESIA, Observatoire de Meudon, France: http://basebe.obspm.fr; the Galactic Wolf-Rayet Catalogue (Crowther et al.) online at the University of Sheffield.

The authors thank the anonymous referee for carefully reading the manuscript and for providing us with constructive comments that improved the readability of the paper. 

\end{acknowledgements}

\bibliographystyle{naa}
\bibliography{aa63558-26}

\begin{appendix}

\begin{figure*}[!htbp]

\section{Additional figures}
\centering
\includegraphics[width=0.88\textwidth]{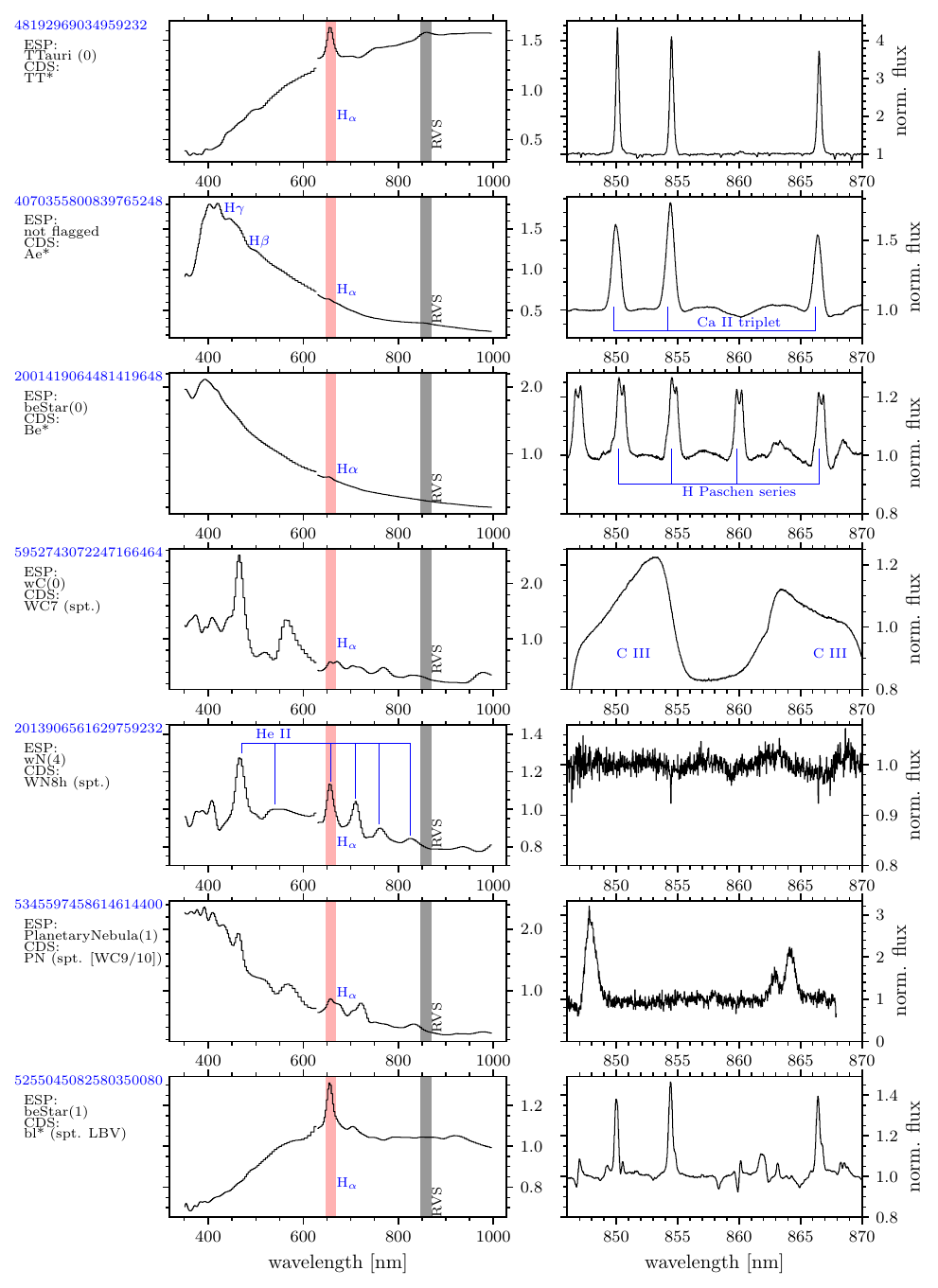}
\caption{\textit{Gaia} spectra, BP/RP and RVS, of various bright emission-line stars. In the left column, the \Gaia\ DR4 source ID is given in blue, followed by the proposed ESP-ELS \linktoap{ap_emission}{classlabel_espels} and \linktoap{ap_emission}{classlabel_espels_flag}, as well as the main object type found in the SIMBAD database (CDS). In the middle panels (i.e. BP/RP spectra), the window used to estimate the H$\alpha$ pseudo-equivalent width and the RVS domain are shown with red and grey shades, respectively. The corresponding RVS spectra are given in the right-hand panel. The BP/RP spectrum is normalised to the flux at $\lambda = 550~\mathrm{nm}$, while the RVS spectrum is normalised at the apparent or pseudo-continuum.}\label{fig:atlas}
\end{figure*}

\clearpage

\begin{figure*}[htbp]
\centering
\includegraphics[width=0.9\textwidth]{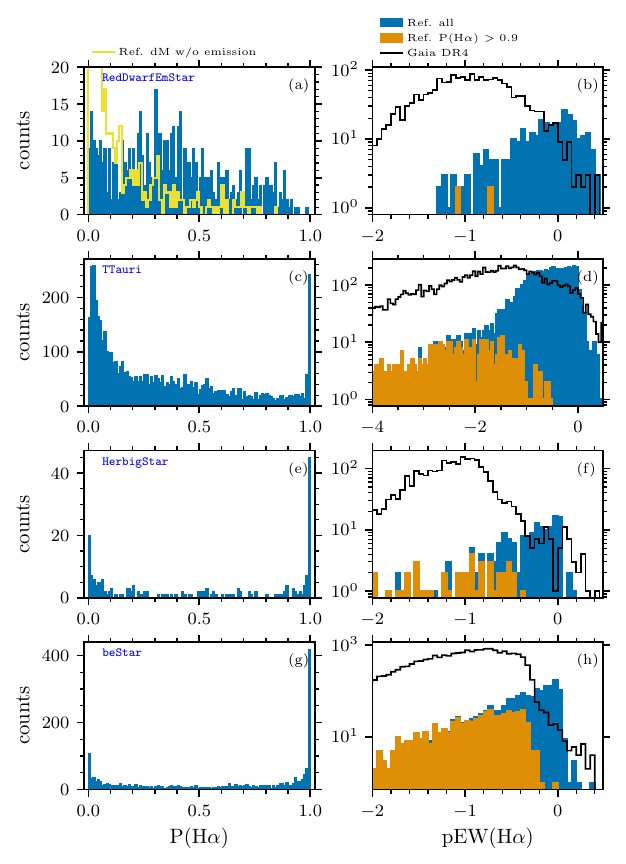}
\caption{Left panels: Distribution with \linktoap{ap_emission}{classlabel_espels} of the P(\halpha) value of emission-line stars belonging to the reference samples of Table~\ref{tab:training}. In panel a, the distribution of P(\halpha) values for the reference sample of dwarf M stars without emission is shown in yellow. Right panels: Same but for the \pew\ values (blue). The corresponding distributions for stars having P(\halpha)$> 0.9$ is shown in orange. The \pew\ distribution for the complete ESP-ELS sample of candidate ELS is plotted in black for each class.}\label{fig:prob.pew}
\end{figure*}

\clearpage

\begin{figure}[htbp]
\centering
\includegraphics[width=0.5\textwidth]{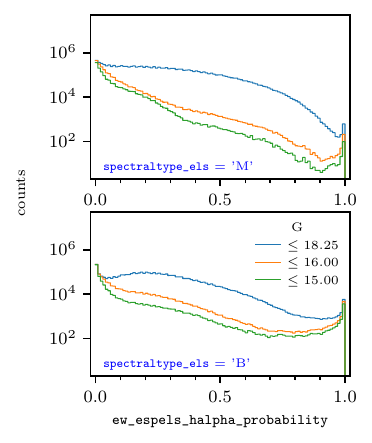}
\caption{P(\halpha) distributions for two extreme spectral type labels, and different upper $G$ magnitude limits (blue, orange, and green lines).}\label{fig:pha.dist}
\end{figure}

\begin{figure}[htbp]
\centering
\includegraphics[width=0.5\textwidth]{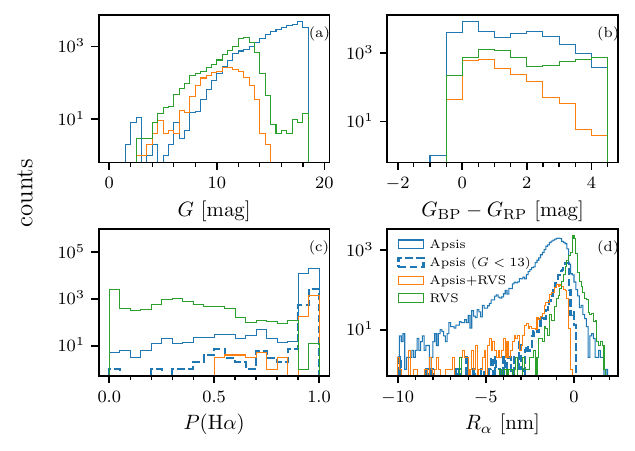}
\caption{$G$ magnitude (a), \Gaia\ colour (b), P(\halpha) (c), \ralpha\ (d) distributions. The distinction is made between targets only detected by the RVS (green) or by the Apsis (blue) pipelines, or by both (orange). In the legend: the labels 'Apsis' and 'RVS' refer to the sample detected exclusively by the Apsis or RVS pipeline only, respectively. Panel (c): The jump at $P(\halpha) = 0.9$ is due to the probability threshold fixed in Sect.~\ref{sec:methods:elslabelling}.}\label{fig:overlap.mag}
\end{figure}

\begin{figure}[htbp]
\centering
\includegraphics[width=0.45\textwidth]{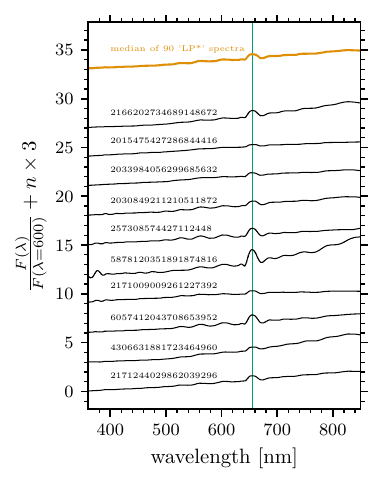}
\caption{Random BP/RP spectra (black curves) chosen among a sample of stars with \linktoap{ap_emission}{classlabel_espels}~=~{\tt HerbigStar} but with main SIMBAD object type `LP*'. The median of the 90 spectra is shown in orange, while the position of the \halpha\ line is indicated by the green vertical line. The \Gaia\ DR4 source ID is noted in black above each spectrum.}\label{fig:lpherbig}
\end{figure}

\begin{figure}[htbp]
\centering
\includegraphics[width=0.5\textwidth]{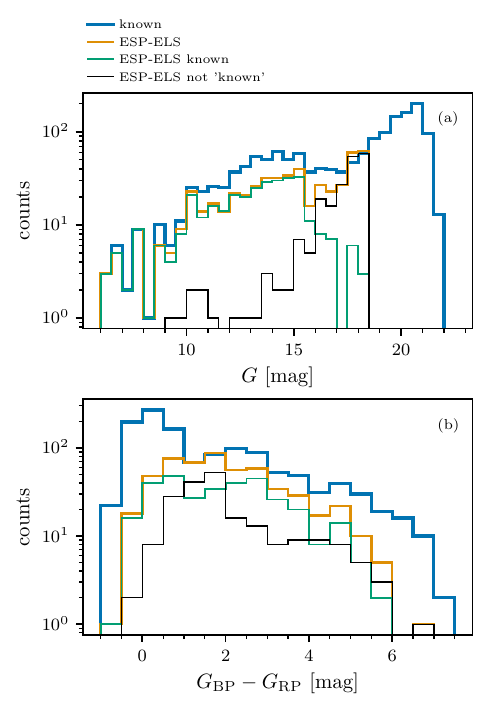}
\caption{Magnitude (panel a) and colour (panel b) distributions of the SIMBAD and GWRC lists of WRs (labelled 'known'; all WR types) and of the ESP-ELS sample ({\tt wC} and {\tt wN}; labelled 'ESP-ELS'). The latter sample is further split into WR stars already listed in SIMBAD or the GWRC ('known') and those not found in either catalogue ('not known').}\label{fig:wr.mag}
\end{figure}

\clearpage

\begin{figure*}
\centering
\includegraphics[width=0.95\textwidth]{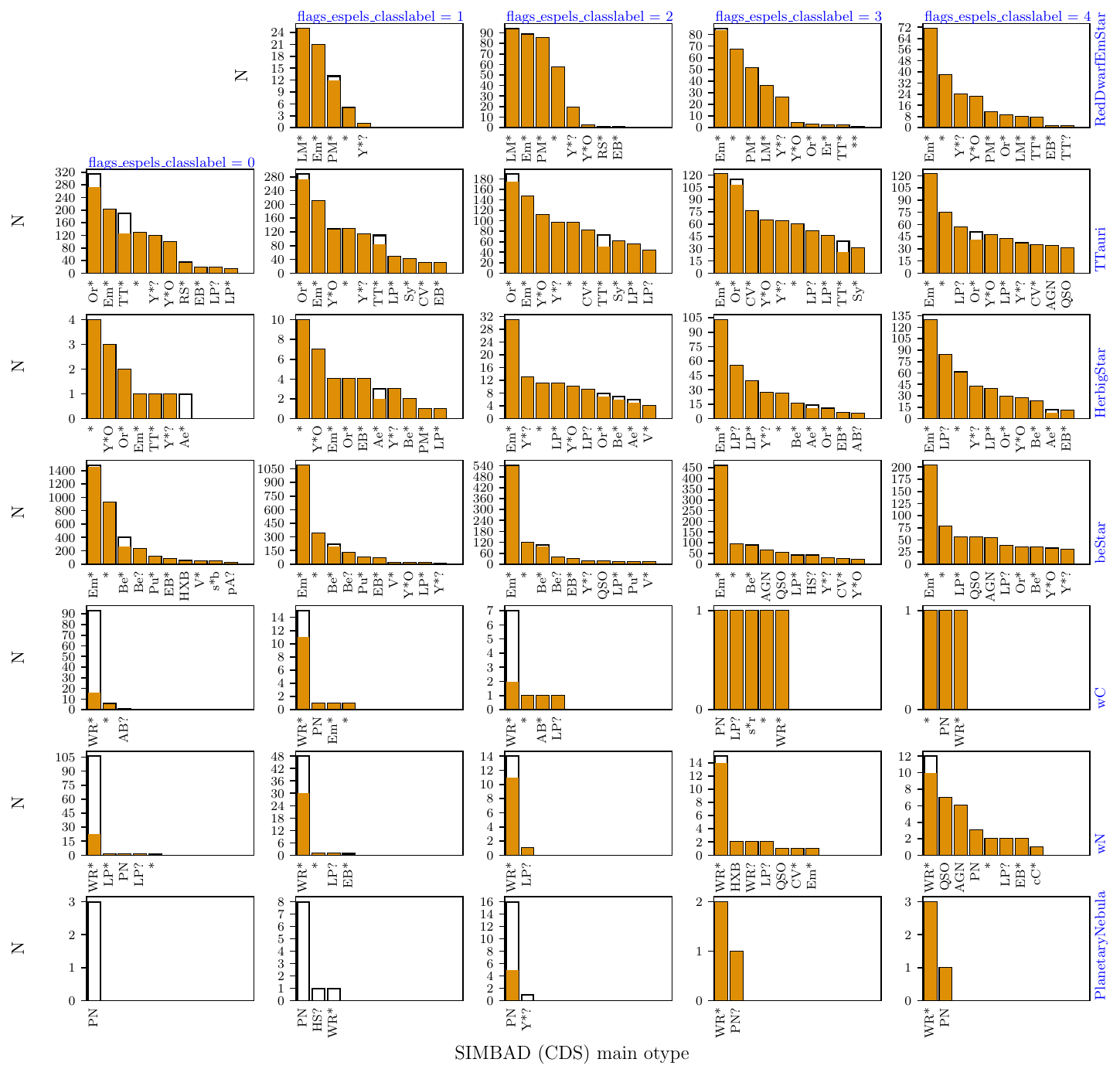}
\caption{Distribution of the SIMBAD (CDS) main object type (otype) among the ELS class labels assigned by ESP-ELS and corresponding \linktoap{ap_emission}{flags_espels_classlabel}. White bins represent the counts of sources belonging to the training sample. A description of the SIMBAD otypes is given in Table~\ref{tab:otypes}.}\label{fig:otype.distribution.espels}
\end{figure*}

\clearpage

\begin{figure*}[!htbp]
\centering
\includegraphics[width=1\textwidth]{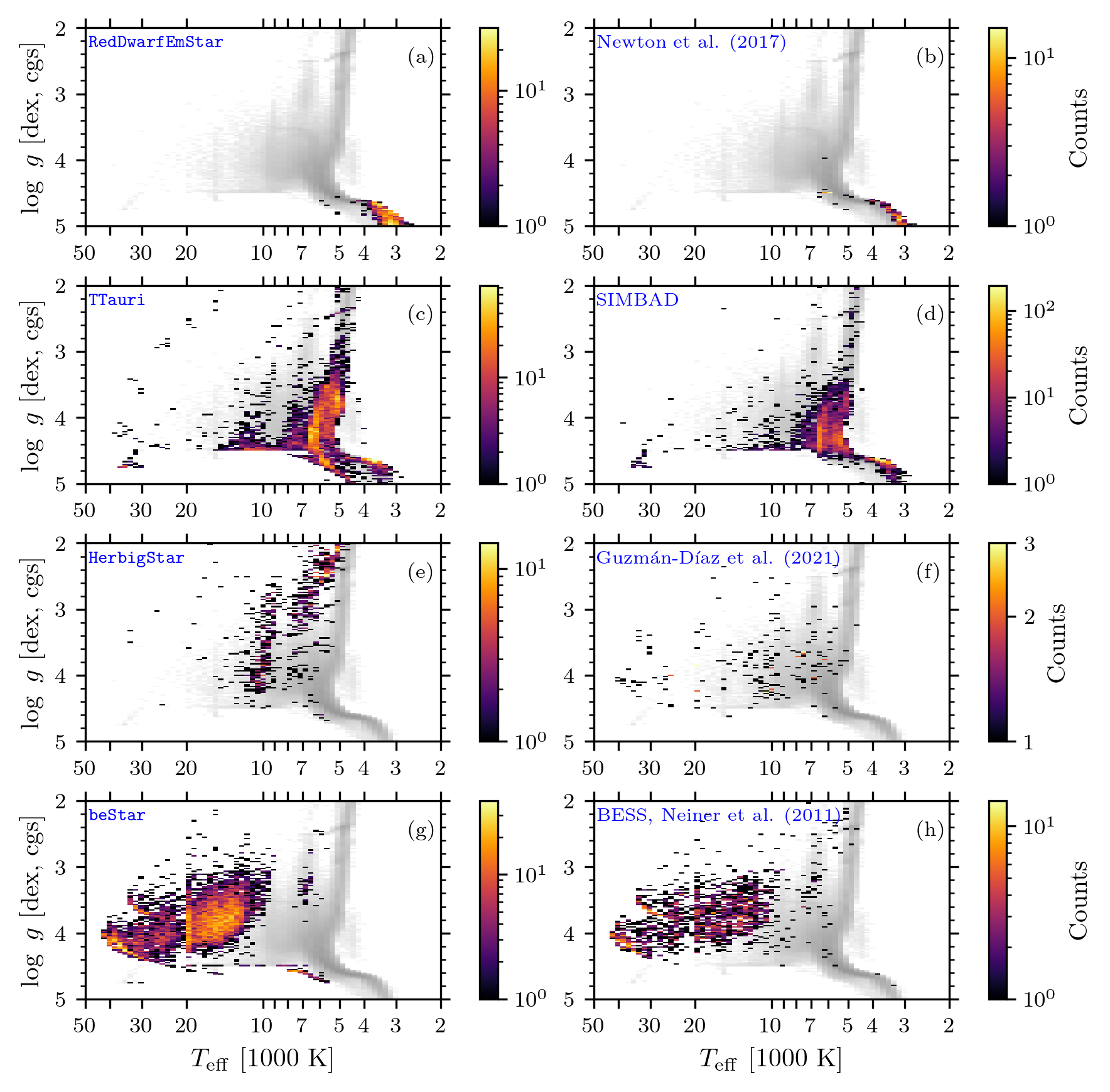}
\caption{Left panels: Kiel diagram of the ESP-ELS sample of emission-line stars for the various \linktoap{ap_emission}{classlabel_espels} values under consideration. The astrophysical parameter values adopted are those found in the \linktoaptab{ap_xp} table, as these were also used for the classification. Gray shades are the astrophysical parameter distributions of \num{1000000} random stars showing, according to ESP-ELS, no significant \halpha\ emission (see the query in Listing~\ref{lst:kiel}). Right panels: Same but for the reference ELS samples cited in Table~\ref{tab:training}.
}\label{fig:kiel.els}
\end{figure*}

\clearpage

\begin{figure*}[!htbp]
\centering
\includegraphics[width=1\textwidth]{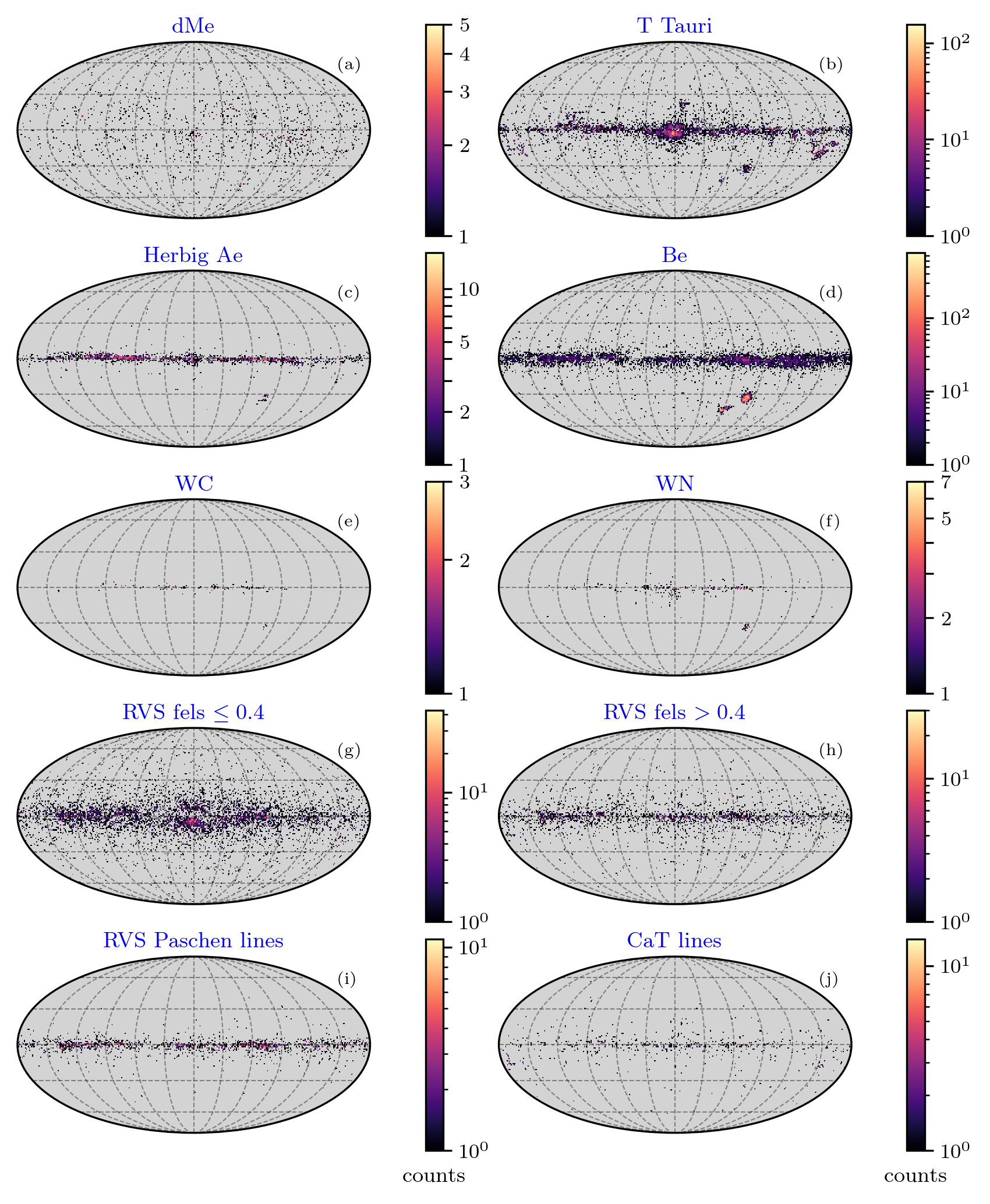}
\caption{Spatial distributions of various samples of emission-line stars detected by the RVS and Apsis pipelines. Panels (a) to (f): Distributions within each \linktoap{ap_emission}{classlabel_espels} sample; Panels (g) and (h): Distribution of the RVS sample of ELS when taking the $\linktoallsource{all_source_rvs}{fraction_emission_lines} \mathrm{~=~RVS~fels}= 0.4$ threshold value adopted in the pipeline to invalidate certain RVS products; Panels (i) and (j): Distribution of the RVS sample of ELS when mainly hydrogen Paschen lines or CaT emissions are observed, respectively.}\label{fig:galactic.distributions}
\end{figure*}

\clearpage

\section{Additional table}

\begin{table}[htbp]
    \caption{SIMBAD's main object types (otype) designations cited in this paper, and their corresponding description.}
    \label{tab:otypes}

\begin{tabular}{ll|ll}
\hline\hline
otype & description & otype & description  \\
\hline
*   & Star                          & Or*  & Orion Variable \\
AB* & Asymptotic Giant Branch Star  & pA?  & Post-AGB Star Candidate \\
Ae* & Herbig Ae/Be Star             & PM*  & High Proper Motion Star \\
AGN & Active Galaxy Nucleus         & PN   & Planetary Nebula \\
Be* & Be Star                       & PN?  & Planetary Nebula Candidate \\
blu & Blue Object                   & Pu*  & Pulsating Variable \\
BY* & BY Dra Variable               & QSO  & Quasar \\
C*  & Carbon Star                   & RS*  & RS CVn Variable \\
cC* & Classical Cepheid Variable    & S*   & S Star \\
CV* & Cataclysmic Binary            & SB*  & Spectroscopic Binary \\
EB* & Eclipsing Binary              & s*b  & Blue Supergiant \\
Em* & Emission-line Star            & s*r  & Red Supergiant \\
Er* & Eruptive Variable             & Sy*  & Symbiotic Star \\
HS? & Hot Subdwarf Candidate        & TT*  & T Tauri Star \\
HXB & High Mass X-ray Binary        & V*   & Variable Star \\
LM* & Low-mass Star                 & WR*  & Wolf-Rayet \\
LP* & Long-Period Variable          & X    & X-ray Source \\
LP? & Long-Period Variable Candidate& Y*?  & Young Stellar Object Candidate \\
Mi* & Mira Variable                 & Y*O  & Young Stellar Object \\
\hline
\multicolumn{4}{p{12.5cm}}{}
\end{tabular}
\tablefoot{More information can be found on the CDS website (\url{https://simbad.u-strasbg.fr/Pages/guide/otypes.htx}).}
\end{table}

\section{Database queries}

\begin{lstlisting}[language=SQLCustom, caption={Query the number of candidate carbon stars having at least 1 RVS spectrum flagged for showing emission.}, label={lst:agbc}]
SELECT COUNT(*) FROM dr4.all_source_rvs AS rvs
INNER JOIN dr4.ap_xp AS xp ON xp.source_id = rvs.source_id
LEFT JOIN dr4.ap_emission AS em ON em.source_id = rvs.source_id
WHERE rvs.fraction_emission_lines > 0
AND xp.spectraltype_espels = 'AGBC' 
AND xp.flags_espels_spectraltype = '0'
AND em.classlabel_espels IS NULL
\end{lstlisting}

\begin{lstlisting}[language=SQLCustom, caption={Request \num{1000000} random astrophysical parameters showing no significant \halpha\ emission.}, label={lst:kiel}]
SELECT TOP 1000000 xp.source_id, xp.teff_gspphot, xp.logg_gspphot 
FROM dr4.ap_xp AS xp
INNER JOIN dr4.gaia_source AS gs ON gs.source_id = xp.source_id
WHERE gs.parallax_over_error > 3
AND xp.teff_gspphot < 100000
AND xp.logg_gspphot < 100000
AND xp.ew_espels_halpha_probability < 0.5
AND random_index < 50000000
\end{lstlisting}

\end{appendix}

\end{document}